\documentclass[acmsmall,nonacm,natbib=false]{acmart}

\usepackage[
datamodel=acmdatamodel,
style=acmnumeric, % use style=acmauthoryear for publications that require it
]{biblatex}
\usepackage{graphicx}
\usepackage{xspace}
\usepackage[unicode]{hyperref}
\usepackage{amsmath}
\usepackage{amsthm}
\usepackage{mathrsfs}
\usepackage{bbm}
\usepackage[bb=boondox]{mathalfa}
\usepackage{cleveref}
\usepackage{algorithm}
\usepackage[noEnd, italicComments, commentColor=gray, indLines]{algpseudocodex}
\usepackage{tikz}
\usepackage{tikz-cd}
\usepackage{color}
\usepackage[most]{tcolorbox}
\usepackage{booktabs}
\usepackage{multicol}

\newcommand\N{\mathbb{N}}
\newcommand{\cO}{O}

\newcommand{\td}{\mathrm{td}}
\def\Directed#1{\vec{#1}}

\newcommand\Enabled{\textsf{Enabled}}
\newcommand\execution{\gamma_1,\dots,\gamma_t,\dots}
\newcommand\CONGEST{{\normalfont\textsc{Congest}}\xspace}
\newcommand\LOCAL{{\normalfont\textsc{Local}}\xspace}
\newcommand\BCONGEST{{\normalfont\textsc{Broadcast Congest}}\xspace}
\newcommand\CONGESTBC{\CONGEST{}\textsubscript{BC}\xspace}
\def\Input{\mathcal I}
\def\Output{\mathcal O}

\newcommand{\startalgo}{\LComment{Algorithm:}}
\newcommand{\startout}{\LComment{Output:}}
\newcommand\routine[1]{\textsc{#1}}
\newcommand\rbc[1]{\routine{BC}_{#1}}
\newcommand\rroute[1]{\routine{Route}_{#1}}
\newcommand{\rorient}[1]{\routine{Orient}_{#1}}
\newcommand{\rbcplus}{\routine{BC}^+}
\newcommand{\rtbc}{\routine{tBC}}
\newcommand{\rdtbc}{\routine{Dir-tBC}}
\newcommand{\rcolor}{\routine{Color}}
\newcommand{\rdcolor}{\routine{Dir-Color}}
\let\vari\textsf
\newcommand{\variable}[2]{#2.\vari{#1}}
\def\Part{\variable{Part}}
\def\Id{\variable{Id}}
\def\bcmsg{\variable{msg}}
\newcommand{\varC}[2]{#2.\vari{C}[#1]}
\let\ali\textbf
\newcommand{\alias}[3][]{\ali{#2}#1_{#3}}
\def\neigh{Neigh}
\def\Neigh#1{\alias[{[#1]}]{\neigh}}
\def\InNeigh#1{\alias[^-{[#1]}]{\neigh}}
\def\OutNeigh#1{\alias[^+{[#1]}]{\neigh}}
\def\inNeigh{\alias[^-]{\neigh}}
\def\Route#1{\alias[{[#1]}]{Route}}
\def\routemessages#1{\alias[{[#1]}]{messages}}
\def\bcmessages{\alias{messages}}
\def\down#1{\alias[{[#1]}]{down}}
\def\up#1{\alias[{[#1]}]{up}}
\def\parts{\alias{parts}}
\newcommand{\Out}[1][]{\alias[#1]{out}}
\def\Gplus{\Directed{G_+}}
\def\Fpart#1#2{\Delta^{\textsf{Part}}_{#1}(#2)}
\def\route#1#2#3{\textsf{route}_{#1}(#2 \rightarrow #3)}
\def\Trans{\mathsf{Trans}}
\def\Alg{\mathsf{ALG}}

\makeatletter
\newcommand\xleftrightarrow[2][]{%
  \ext@arrow 9999{\longleftrightarrowfill@}{#1}{#2}}
\newcommand\longleftrightarrowfill@{%
  \arrowfill@\leftarrow\relbar\rightarrow}
\makeatother
\newcommand{\triangleqed}{\renewcommand{\qedsymbol}{\ensuremath{\triangle}}}

\def\Nesetril{Ne\v{s}et\v{r}il\xspace}
\def\NesetrilPOM{\cite{NesetrilM16}\xspace}
\def\Peleg{\cite{peleg2000distributed}\xspace}
\def\BarenboimElkin{\cite{barenboim2013distributed}\xspace}
\def\Transformer{\cite{transformer24}\xspace}
\def\Unison{\cite{devismes2025being}\xspace}

\theoremstyle{acmplain}
\newtheorem{theorem}{Theorem}[section]
\newtheorem{lemma}[theorem]{Lemma}
\newtheorem{corollary}[theorem]{Corollary}
\newtheorem{proposition}[theorem]{Proposition}
\theoremstyle{acmdefinition}

\newtheorem{claim}{Claim}[theorem]

\title{Silent Self-Stabilizing Low Treedepth Coloring}
\author{Lélia Blin}
\affiliation{
    \institution{Université Paris Cité, CNRS, IRIF}
    \city{Paris}
    \country{France}
}
\email{lelia.blin@irif.fr}
\author{Pierre Fraigniaud}
\affiliation{
    \institution{Université Paris Cité, CNRS, IRIF}
    \city{Paris}
    \country{France}
}
\email{pierre.fraigniaud@irif.fr}
\author{Sylvain Gay}
\affiliation{
    \institution{Université Paris Cité, CNRS, IRIF}
    \city{Paris}
    \country{France}
}
\affiliation{
    \institution{École Normale Supérieure}
    \city{Paris}
    \country{France}
}
\email{sylvain.gay@univ-orleans.fr}
\author{Ioan Todinca}
\affiliation{
    \institution{LIFO, Université d'Orléans and INSA Centre-Val de Loire}
    \city{Orléans}
    \country{France}
}
\email{ioan.todinca@univ-orleans.fr}

\def\jolimail#1#2{\href{mailto:#2}{#1 <#2>}}
\authorsaddresses{Authors' contact information:
    \jolimail{Lélia Blin}{lelia.blin@irif.fr},
    \jolimail{Pierre Fraigniaud}{pierre.fraigniaud@irif.fr},
    \jolimail{Sylvain Gay}{sylvain.gay@univ-orleans.fr},
    \jolimail{Ioan Todinca}{ioan.todinca@univ-orleans.fr}.
}

\date{}

\bibliography{biblio}

\begin{document}

\begin{abstract}
It was recently shown by Blin et al.~[STOC 2026] that a wide class of safety predicates for networks, namely those expressible in the first-order (FO) logic of graphs, can be decided by a distributed algorithm running in $O(\log n)$ rounds in CONGEST, for a large classes  of $n$-node graphs, namely, the graph classes of bounded expansion. The latter includes planar graphs, graphs of bounded genus, graph of bounded maximum degree, graphs of bounded treewidth, graphs excluding a fixed graph as topological minor, etc.
This demonstrates that not only FO properties can be decided efficiently in graph classes of bounded expansion in the \emph{centralized} setting, as established by Dvor{\'{a}}k et al. [FOCS 2010], but this holds in the \emph{decentralized} setting too. 
For instance,  in graphs of bounded genus, deciding $H$-freeness for any connected graph~$H$, as well as deciding whether there exist twin nodes, can be done in $O(\log n)$ rounds in CONGEST.  
One central tool in the algorithm by Blin et al. is the distributed \emph{low treedepth} coloring algorithm for graphs of bounded expansion by Nešetřil and Ossona de Mendez [Dist. Comp.~2016], running in $O(\log n)$ rounds in CONGEST. 
The algorithm by Blin et al.~however suffers from some limitations. While one of the objectives of this algorithm is to check the correctness of distributed systems subject to faults, this algorithm is in itself \emph{not} fault-tolerant. 

We address this limitation by designing a \emph{self-stabilizing} algorithm computing a low treedepth coloring of graphs with bounded expansion, with $O(\log n)$ time and space complexity. Our algorithm can directly be used as a building block for the design of an efficient self-stabilizing algorithm deciding FO predicates in graphs of bounded expansion. 
Our algorithm is designed under the standard \emph{asynchronous} state model, with an \emph{unfair} scheduler. It has the same $O(\log n)$ round complexity as the algorithm by Nešetřil and Ossona de Mendez, and thus does not incur any slowdown in synchronous environments, while tolerating much more adversarial environments, including transient failures, asynchrony, etc. 
Furthermore, its low space complexity of $O(\log n)$, which could not be obtained using existing automatic transformers,  ensures efficient communications between nodes, and enables the implementation of redundancy techniques. Finally, our algorithm is \emph{silent}, i.e., the contents of its variables remain unchanged once it has converged. 

The design and analysis of our algorithm require several novelties, beside fixing bugs in one of the procedures of the original CONGEST algorithm for low treedepth coloring. 
First we introduce original self-stabilizing procedures for routing messages along the edges of virtual overlay graphs. An important result of independent interest is then the design of self-stabilizing algorithms for overlay graphs using these procedures, and thus supporting the additional constraint of arbitrary message delays. 
Second, we introduce a new mechanism for encoding large output variables in failure-prone environments by distributing them among neighbors, and we show how to compose several self-stabilizing procedures using this new mechanism. 
Our proof of correctness also requires novel techniques. First, we introduce a reduction of the proof for an unfair scheduler to a framework similar to executions under a weakly fair scheduler. Second, we establish the convergence of our algorithm gradually thanks to an original network partition technique. 

Overall, the main outcome of this paper is that a wide class of safety predicates can be monitored in a wide class of networks, \emph{in a distributed fault-tolerant manner}.
\end{abstract}

\maketitle

%%%%%%%%%%%%%%%%%%%%%%%%%%%%%%%%%%
\newpage
\setcounter{page}{1}
%%%%%%%%%%%%%%%%%%%%%%%%%%%%%%%%%%

%%%%%%%%%%%%%%%%%%%%%%%%%%%%%%%%%%
\section{Introduction}
\label{sec:intro}
\subsection{Context and Objective}

\subsubsection{Subgraph Detection and Graphs of Bounded Expansion} 

Given a fixed connected graph~$H$, solving $H$-freeness consists of deciding whether or not an input graph $G$ contains an isomorphic copy of $H$ as a subgraph. In the distributed setting, the processing nodes are assumed to be the vertices of the graph~$G$, and they are assumed to communicate along its edges. The nodes must unanimously  accept if $G$  is $H$-free, and at least one node must reject otherwise. Under the standard CONGEST model~\cite{peleg2000distributed}, this type of problems is known to be hard for many graphs~$H$, even for $k$-node cycles~$C_k$. For instance, deciding $C_4$-freeness in $n$-node graphs $G$ requires $\tilde\Omega(\sqrt{n})$ rounds~\cite{DruckerKO13}, and,  for every $k\geq 2$, deciding $C_{2k+1}$-freeness even requires $\tilde\Omega(n)$ rounds~\cite{KorhonenR}. 

It may seem at a first glance that such decision problems should become easier in sparse graphs. This is however not necessarily the case. For instance, deciding $C_6$-freeness requires $\tilde{\Omega}(\sqrt{n})$ rounds even in the class of graphs with bounded degeneracy~\cite{BlinFF+2026}. Still, what about  planar graphs? Is $H$-freeness efficiently solvable in this class of graphs? More generally, what about graphs excluding a finite set of graphs as topological minors, distinct from the mere set $\{K_5,K_{3,3}\}$ characterizing planarity? Nešetřil and Ossona de Mendez~\cite{NesetrilM16} answered these questions by identifying wide classes of sparse graphs for which deciding $H$-freeness can be done in just $O(\log n)$ rounds in CONGEST, for each and every connected graph~$H$. 

Roughly, the classes of graphs identified in~\cite{NesetrilM16} are those satisfying that their average node-degrees remain bounded ``at all scales''. This property essentially means that even if groups of nearby nodes are merged into single nodes, the average degree of the resulting graph remains bounded (the bound depends on the maximum distance between two nodes merged into one). Such classes of graphs are very general. They do include planar graphs, graphs of bounded genus, graphs of bounded treewidth, graphs excluding a finite set of graphs as minors or topological minors,  etc.

More specifically, a class of graphs $\mathcal{G}$ has \emph{bounded expansion}~\cite{NesetrilM06,NesetrilOdM12} if, for every non-negative integer~$r$, and for every $G\in \mathcal{G}$, any graph obtained from $G$ by contracting vertex-disjoint induced subgraphs of radius at most~$r$, and removing the remaining vertices, has average node-degree at most $d$ where $d$ depends only on $r$ and~$\mathcal{G}$. For instance,  the class  of graphs with maximum degree~$\Delta$ has bounded expansion, with $d=\Delta(\Delta-1)^r$, and the class of planar graphs has also bounded expansion, with $d=6$ for all~$r$. Nešetřil and Ossona de Mendez~\cite{NesetrilM16} have shown that, for every connected graph~$H$, and for every graph class $\mathcal{G}$ of bounded expansion, $H$-freeness in $\mathcal{G}$ can be decided in $O(\log n)$ rounds in CONGEST. 

\subsubsection{Low Treedepth Coloring and Distributed Model Checking}

The main tool used by Nešetřil and Ossona de Mendez for designing their efficient CONGEST algorithm deciding $H$-freeness is called \emph{low treedepth coloring}~\cite{NesetrilM06}. Roughly, they showed that, for every class of graphs $\mathcal{G}$ with bounded expansion, and for every positive integer~$k$, there exists an $O(\log n)$-round CONGEST algorithm that properly colors the vertices of any graph $G\in\mathcal{G}$ with a number $c$ of colors, where $c$ depends only on $k$ and~$\mathcal{G}$, satisfying a very particular property. This property states that, for every set $S\subseteq \{1,\dots,c\}$ of at most $k$ colors, the subgraph $G[S]$ of $G$ induced by the nodes with colors in~$S$ has a specific structure: it can be embedded in a rooted forest $F$ of bounded depth, where every edge of $G$ connects a node with an ancestor or a descendant of that node in~$F$. (This property is actually captured by the concept of \emph{treedepth}, which will be formalized later in the paper.) 

The algorithm in~\cite{NesetrilM16} for $H$-freeness (where $H$ is connected) is then based on the following observation. Let $k=|V(H)|$ be the number of vertices of~$H$, and, given any input graph $G=(V,E)$, let us consider a low treedepth coloring of $G$ for~$k$, using $c$ colors. Since $H$ has $k$ nodes, we have that $H$ appears as a subgraph of~$G$ if and only if there exists a set $S\subseteq \{1,\dots,c\}$ of at most $k$ colors such that $G[S]$ contains $H$ as a subgraph. Thanks to the particular structure of $G[S]$, deciding whether $G[S]$ contains $H$ as a subgraph can be done in $O(1)$ rounds (see~\cite{FominFMRT24,NesetrilM16}). It is therefore sufficient to consider the $\binom{c}{k}=O(1)$ possible sets $S$ of $k$ colors for deciding whether $H$ is a subgraph of $G$ or not. Therefore, the main ingredient for deciding $H$-freeness is indeed the $O(\log n)$-round CONGEST algorithm computing low treedepth colorings of any input graph $G$, whenever $G$ is taken from a class of graphs $\mathcal{G}$ with bounded expansion.

In fact, the $O(\log n)$-round CONGEST algorithm for low treedepth coloring in~\cite{NesetrilM16} can be used for deciding way more properties than just $H$-freeness. Indeed, it was recently shown~\cite{BlinFF+2026} that this algorithm can be used as a corner stone for checking whether any graph $G$ taken from a family of graphs $\mathcal{G}$ of bounded expansion satisfies any given property $\varphi$ expressible in the first-order (FO) logic of (labeled) graphs. This result demonstrates that not only FO properties can be decided efficiently in graph classes of bounded expansion in the \emph{centralized} setting, as established in~\cite{DvorakKT10}, but this holds in the \emph{decentralized} setting too.

In particular, the algorithm in~\cite{BlinFF+2026} enables to decide whether every node~$v$ satisfies a local FO property $\varphi(v)$ with one free variable, in $O(\log n)$ rounds in CONGEST. Such local FO properties include deciding, for all nodes~$v$ in parallel, whether $v$ belongs to an isomorphic copy of a given graph~$H$, but they go beyond that. For instance, they enable expressing properties such as the existence of a twin node (i.e., a node with the same neighborhood as~$v$), as well as any Boolean combinations of inclusion/exclusion of particular local structures. As for merely deciding $H$-freeness, the low treedepth coloring algorithm of Nešetřil and Ossona de Mendez plays a central role in the efficient algorithm in~\cite{BlinFF+2026} for distributed model checking (local) FO formulas in graphs of bounded expansion. 

\subsubsection{On the Limits of Distributed Model Checking in CONGEST}

One major application of distributed model-checking is \emph{fault-tolerance}. Indeed, this mechanism allows the network to check whether it satisfies some (local or global) safety predicate~$\varphi$, without relying on any external entity. This predicate may be violated due to errors occurring in the network (pointers may be broken, variables may be subject to overflow, etc.), or even malicious attacks. It is therefore of the utmost importance that the network remains under surveillance, for raising an alarm, or launching a recovery procedure in case it happens to stop satisfying~$\varphi$. The algorithm in~\cite{BlinFF+2026} enables to detect that a safety predicate~$\varphi$ expressed in FO is violated, but there is a catch: this algorithm is actually \emph{not} fault-tolerant in itself. That is, there is an inherent weakness in the design of model-checking algorithms in CONGEST, as these algorithms may themselves be very much sensitive to  errors or attacks modifying their executions, whereas their role is precisely to detect such misbehavior of the network. Letting these erroneous executions undetected ruins the whole approach, as an erroneous execution of the model-checker may let an erroneous network state undetected. 
The question addressed in this paper is thus the following: \emph{Is it possible to push further the approach followed in~\cite{BlinFF+2026} via the design of \underline{fault-tolerant} distributed model-checking algorithms?} 

As low treedepth coloring is \emph{the} central tool in this contex, the answer to this question heavily depends on whether it is possible to design a fault-tolerant distributed low treedepth coloring algorithm. Indeed, as we shall see further, the other ingredients used in~\cite{BlinFF+2026} (mainly distributed quantifier elimination) can be easily be made fault-tolerant in an efficient manner using existing tools (e.g., the recent transformer from~\cite{transformer24}). 

\subsection{Our results}

We approach fault tolerance from the perspective of the general framework of self-stabilization.  Recall that an algorithm is \emph{self-stabilizing}  if it computes a correct output \emph{starting from any initial configuration}. Self-stabilizing  algorithms are thus robust to transient failures, as if some variables are corrupted due to internal faults or attacks, the algorithm will still eventually produce a correct output once the faults and the attacks end. Our main contribution is an efficient self-stabilizing algorithm for low treedepth decomposition. 

\begin{theorem}[informal]
    For every class of graphs $\mathcal{G}$ of bounded expansion, and for every $k\geq 1$, there exists a self-stabilizing algorithm that, for every $n$-node graph $G\in \mathcal{G}$, computes a low treedepth coloring of $G$ with $c$ colors, where $c$ depends only on $k$ and~$\mathcal{G}$, with time and space complexity $O(\log n)$. 
\end{theorem}

Our algorithm is designed under the standard \emph{state model}. It performs in \emph{asynchronous} networks with an \emph{unfair} scheduler. Importantly, our algorithm has the same $O(\log n)$ round complexity as the algorithm in~\cite{NesetrilM16}. Hence, our algorithm does not incur any slowdown in a synchronous environment, while tolerating much more adversarial environments (asynchrony, transient failures, etc.). Our algorithm is \emph{silent}, that is, once the algorithm has converged, the content of the nodes' variables does not change. 
Last but not least, the space complexity of our algorithm is kept essentially as small as it could be, as even storing a node identifier requires $\Omega(\log n)$ bits in $n$-node networks. Such a low space complexity is desirable as it guarantees low communication cost between nodes, and enables using redundancy techniques by replicating variables. 

One major consequence of our algorithm is  that the model checking algorithm from~\cite{BlinFF+2026} can be adapted so that it can tolerate transient failures modifying the content of its variables, without increasing its time and space complexities. Therefore, 
our result not only guarantees that it is possible to effectively verify the compliance of a distributed network with respect to a safety predicate expressed in first-order logic of (labeled) graphs, but also that this verification itself can be made fault-tolerant. Table~\ref{table:summary} places our findings in the context of current knowledge on the subject. 

\begin{table}[htb]
    \centering
    \begin{tabular}{|c|c|c|c|c|}
       \hline 
       reference & Predicate & Framework & Computing model  & Fault-tolerant \\
       \hline
       \cite{DvorakKT10} & FO & sequential & Turing Machine & --  \\
       \cite{PilipczukST18} & FO & parallel & AC-circuit & --  \\
       \cite{NesetrilM16} & $H$-freeness & distributed & BROADCAST CONGEST & no \\
       \cite{BlinFF+2026} & FO & distributed & BROADCAST CONGEST & no \\
       $[$this paper$]$ & FO & distributed & State Model & yes (self-stabilizing) \\
       \hline
    \end{tabular}
    \caption{State of the art of model-checking graph predicates in classes of bounded expansion}
    \label{table:summary}
\end{table}

Finally, as a byproduct of our self-stabilizing variant of the low treedepth coloring algorithm in~\cite{NesetrilM16}, it is worth mentioning that it provides a way to approximate the degeneracy\footnote{The degeneracy of a graph is the smallest integer $k$ such that every subgraph has at least one vertex of degree at most~$k$. The degeneracy is a 2-approximation of \emph{arboricity}, which is an important parameter for the design of efficient algorithms solving graph problems such as maximal independent set or coloring.} of a graph in a self-stabilizing manner. Specifically, given an integer~$k$, the algorithm either returns that the degeneracy is larger than~$k$, or it provides an acyclic orientation of the edges with in-degree at most $(2+\varepsilon)k$. 

\subparagraph{Our Techniques.}

Our self-stabilizing algorithm is based on the algorithm from~\cite{NesetrilM16} designed for CONGEST, but several of its subroutines  had to be entirely redesigned for guaranteeing fast and memory-efficient self-stabilization. For this purpose, several new tools had to be introduced. We summarize here some of the major changes and novelties in the design and analysis of our algorithm, beside fixing bugs in one of  the procedures in the original algorithm. 
\begin{enumerate}
    \item  We introduce original self-stabilizing procedures for routing messages along the edges of virtual overlay graphs. An important result of independent interest is then the design of self-stabilizing algorithms for overlay graphs using these procedures, and thus supporting the additional constraint of arbitrary message delays.  

    \item For saving space, we design a new form of encoding for large outputs, which are distributed among neighboring nodes. A self-stabilizing decoding function allows every node to recover its output upon request. We show that this new mechanism enables to combine multiple procedures, with the distributed output of one serving as the input to the next. 

    \item For proving the correctness of our algorithm, we combine two novel techniques. 
    \begin{enumerate}
        \item First, we reduce our proof for an unfair scheduler to a framework bearing similarities with executions under weakly fair scheduler. (The latter guarantees that nodes that are continuously activatable are eventually activated.)
    
        \item Second, we design a network partition technique that allows us to design an original proof that splits the nodes into a collection of (possibly empty) sets for which it is possible to establish convergence gradually.
    \end{enumerate}
\end{enumerate}

\subsection{Related Work}

\subparagraph{Coloring Problems.} 

For more than 30 years, since the seminal work by Linial~\cite{Linial92}, various forms of graph coloring have been considered in the distributed computing framework (typically, in either \LOCAL or \CONGEST models). This includes $(\deg+1)$-coloring~\cite{GhaffariK21}, weak coloring~\cite{Kuhn09,NaorS95}, defective coloring~\cite{FuchsK23}, partial coloring~\cite{DasFR23}, etc., to mention just some of the most recent contributions in this domain. Note that many of these contributions use the celebrated Cole and Vishkin algorithm~\cite{COLE198632} as a sub-procedure. This will also be the case in this paper. 

Interestingly, some of these coloring problems have been considered in specific graph families of bounded expansion, such as $(\Delta+1)$-coloring in graphs of maximum degree~$\Delta$~\cite{BarenboimEG22,FraigniaudHK16}, or $k$-coloring in planar graphs for small values of~$k$~\cite{ChechikM19,Postle19}.
However, very few of these algorithms are self stabilizing, with the notable exception of~\cite{BarenboimEG22,FuYZ25}. Up to our knowledge, distributed low treedepth coloring has  been addressed only in \cite{NesetrilM16}. 

\subparagraph*{Algorithmic Meta-Theorems for Distributed Decision and Certification.}

A recent trend in distributed computing focuses on the design of distributed algorithms for graphs of bounded width-parameters, including 
graphs of bounded treedepth~\cite{FeuilloleyBP22,FominFMRT26}, 
graphs of bounded pathwidth~\cite{BaterisnaC25}, 
graphs of bounded treewidth~\cite{FraigniaudMRT24}, 
graphs of bounded cliquewidth~\cite{FraigniaudM0RT23}, and
graphs of bounded expansion~\cite{BlinFF+2026,FominFG0RT25}. 
In particular, the recent paper~\cite{BlinFF+2026} explicitly uses the low treedepth coloring in~\cite{NesetrilM16} to extend  distributed model checking of (local or global) FO formulas from the rather small class of graphs with bounded treedepth to the large class of graphs with bounded expansion.  

To our knowledge, \cite{BlinFF+2026,FominFG0RT25} are the only two contributions focusing on the design of distributed algorithms for arbitrary classes of graphs with bounded expansion. For specific classes of graphs with bounded expansion, in addition to the aforementioned papers on vertex-coloring for graphs of maximum degree~$\Delta$ or for planar graphs, one can mention~\cite{FeuilloleyF0RRT23} on graphs of bounded genus, and  \cite{AbrahamG06} on graphs excluding a fixed minor. It is worth pointing out that many of these contributions (e.g., \cite{BlinFF+2026,FeuilloleyBP22,FominFG0RT25,FraigniaudMRT24,FraigniaudM0RT23}) focus on the design of distributed certification mechanisms (e.g., PLSs~\cite{KormanKP10}), which is a concept at the core of the design of \emph{silent} self-stabilizing algorithms~\cite{BlinFP14}. Our paper does not  use an independent distributed certification mechanism for detecting illegal configurations of the systems. Instead, this mechanism is embedded in the update rules of our algorithm.  

\subparagraph*{Transformers.} 

Many different tools have been designed for automatically transforming an algorithm $A_1$ designed for a model $M_1$ to solve a problem $P$ into an algorithm $A_2$  designed for another model~$M_2$ but also solving~$P$. Typical examples are the \emph{synchronizers} in~\cite{Awerbuch85,AwerbuchP90b,PelegU89a,devismes2025being}, which transform algorithms designed for synchronous networks into algorithms designed for asynchronous networks. Closely related to our work is the recent \emph{transformer} from~\cite{transformer24}. This transformer takes as input an algorithm designed for the state model with a synchronous scheduler, and returns a silent self-stabilizing  algorithm designed for the state model with an unfair scheduler. An interesting feature of this transformer is that it preserves time-efficiency, in the sense that if there is a known bound $T$ on the time complexity of the original algorithm, then the transformed algorithm converges in $T$ rounds. However, the space complexity is not preserved. Indeed, if the original algorithm has space complexity~$S$, then the transformed algorithm has space complexity $O(S\cdot T)$. This is why we do not use this transformer for the design of our self-stabilizing low treedepth coloring algorithm, despite its elegance and time-efficiency. However, we use it as a subrouting for the design of our model checker of FO formulas. 

\subsection{Organization of the Paper}

The next section (Section~\ref{sec:model}) recalls the \CONGEST and State models, and reminds  the reader with the main algorithmic concepts related to self-stabilization. It also provides the reader with the standard definitions of treedepth, low treedepth coloring, and bounded expansion, before recalling the results by \Nesetril and Ossona de Mendez~\cite{NesetrilM16}, and by  Blin et al.~\cite{BlinFF+2026} for model-checking FO formula. Last but not least, Section~\ref{sec:model} formally states our main results. Section~\ref{sec:summary-techniques} provides a detailed technical survey of the techniques used for proving our main results. Finally, Section~\ref{sec:conclusion} concludes this extended abstract. 

The appendix includes the complete proof of our self-stabilizing algorithm for low treedepth coloring. 
Section~\ref{sec:iopb} introduces our mechanism used for encoding a large output of any node $v$ in a compact manner by distributing this output to $v$'s neighbors. This section also revisits the composition of self-stabilizing algorithms taking advantage of this mechanism, and shows that it is indeed robust to composition. 
Section~\ref{sec:orientation} is dedicated to a central tool in our algorithm, consisting of providing an acyclic orientation with constant in-degree to graphs of bounded degeneracy. 
Section~\ref{sec:lowtd} then provides the reader with the detailed description of our self-stabilizing algorithm for low treedepth coloring, and completes the proof. 

\section{Definitions and Formal Statements of our Results}
\label{sec:model}

This section provides the formal statement of our results, including the definitions of the different computing models used in the paper, and of the different logic and graph classes of our interest.  

\subsection{The \CONGEST model}
\label{sec:model:congest}

In the \CONGEST model \Peleg, the network is modeled as a simple
undirected connected graph \(G=(V,E)\), i.e., no self-loops nor multiple edges.
We denote by \(n = |V|\) the number of nodes of \(G\), and by \(D\) its diameter. Each node has a  identifier, which is unique in the network, and stored on
\(\mathcal O(\log n)\) bits. More precisely, the nodes are assumed to know a polynomial  upper  bound $N$ on \(n\), and the identifiers are in $\{0,\dots,N-1\}$. Initially, every node knows only its own identifier, the bound $N=\mbox{poly}(n)$ on the range of identifiers, and possibly its input if the problem at hand has inputs. 
Computation proceeds as a sequence of \emph{synchronous} rounds. At each round, each
node sends one message to each of its neighbors,  receives the message sent by each of its neighbors, and performs some local computation. The size of the messages is restricted to be \(\mathcal O(\log n)\)
bits. Thus, in particular, a message can contain at most a constant number of node identifiers. 
%
%\subparagraph{Remark.}
%
The algorithm by  \Nesetril and Ossona de Mendez~\cite{NesetrilM16} runs under
a restricted variant of \CONGEST, referred to as the \textsc{Broadcast} \CONGEST model, abbreviated in \CONGESTBC. In this model, at every round, each node must send a \emph{same} $O(\log n)$-bit message to all its neighbors.

\subsection{State Model and Self-Stabilization}
\label{sec:model:state-model}

\subsubsection{The State Model} 

As the \CONGEST model, the \emph{atomic-state model}~\cite{Dijkstra74}, often simply referred to as the \emph{state model}, also assumes a network modeled as a simple connected undirected graph \(G=(V,E)\) with $n$ nodes, in which each node $v$ is provided with a unique identifier $\mathsf{Id}(v)$ on $O(\log n)$ bits. 
We may abuse notation throughout the paper by using $v$ instead of $\mathsf{Id}(v)$ for $v$'s identifier. 
As for the \CONGEST model, the nodes are assumed to know a polynomial  upper  bound $N$ on \(n\), and the identifiers are in $\{0,\dots,N-1\}$. 
The state model however differs from  the \CONGEST
model in two important aspects. 

First, instead of exchanging messages with its neighbors, each node can directly read its
neighbors' local variables. More precisely, the \emph{state} of a node is defined as the content of each of its variables. The state model assumes that a node can atomically read the states of all its neighbors. 

The second difference with the \CONGEST model is that computation is \emph{asynchronous}. Asynchrony is modeled as follows.  A \emph{configuration} of the network is a vector whose each entry is a node state, ordered according to the identifiers.  We denote by \(\Gamma\)
the set of all possible configurations of the network.
Algorithms in the state model are traditionally described as a (finite) set of \emph{rules} of the form
$
label: guard \rightarrow action.
$
The label is merely a way to refer to rules. The guard is a Boolean predicate on the state of closed neighborhoods\footnote{Given a graph $G=(V,E)$, the open neighborhood of $v\in V$ is the set $N(v)=\{w\in V\mid \{v,w\}\in E\}$, and its closed neighborhood is the set $N[v]=\{v\}\cup N(v)$.}. That is, given  the state of any node~$v$, and given the states of $v$'s neighbors, \emph{guard} returns \emph{true} or \emph{false}. 
When the guard of a rule is true at a node~$v$, the rule is said to be 
\emph{enabled} at node~$v$. An enabled rule at node $v$ may then be \emph{activated}, in which case node $v$ updates its state according to
 \emph{action}, which is a local procedure taking the state of a closed neighborhood as input, and returning a state as output. 

A node for which at least one rule is enabled is said to be enabled.
The set of enabled nodes in a configuration \(\gamma\in\Gamma\) is denoted by \(\Enabled(\gamma)\). Computation proceeds as a sequence of \emph{steps}. At each step, an adversarial \emph{scheduler}, a.k.a.~\emph{daemon}, chooses a
non-empty subset of enabled nodes in the current configuration~$\gamma$. These nodes are activated
simultaneously, and they atomically update their states by applying the enabled rule (if more than one rules is enabled at a node, then, depending on the algorithm, either all the corresponding actions are performed, or only the action of the rule with minimum label).

Different fairness assumptions can be made on the adversarial daemon. In this paper we focus on the least constrained daemon. That is, we assume the \emph{unfair} daemon, also referred to the \emph{fully asynchronous} daemon. The unfair daemon 
is simply subject to \emph{no} fairness constraints, as long as it activates at least one enabled node if there is any. 

\subsubsection{Round and Space Complexity}

In the state model, an execution is 
described as a (possibly infinite) ordered sequence of configurations $(\gamma_t)_{t\geq 0}$.  We assume that executions are maximal in
the sense that, for any finite execution $\gamma_0,\dots,\gamma_t$ with $t\geq 0$, the last configuration \(\gamma_t\) satisfies
\(\Enabled(\gamma_t) = \varnothing\).

The \emph{round} starting at a state \(\gamma_r\), $r\geq 0$, in an execution $(\gamma_t)_{t\geq 0}$ is the smallest
    (possibly infinite) subsequence $\sigma=(\gamma_{r+t})_{t\geq 0}$
     such that, for every \(v \in \Enabled(\gamma_r)\), either \(v\) is activated at some step $r+t$ of~$\sigma$, or it is \emph{disabled} at some step $r+t$ of~$\sigma$, i.e., \(v\not\in\Enabled(\gamma_{r+t})\).
The \emph{round complexity} of an algorithm \(\mathcal A\) is the maximum, taken over all executions of \(\mathcal A\), of the number of consecutive
    rounds of \(\mathcal A\) in that execution. 
 
The \emph{space complexity} of an algorithm  \(\mathcal A\) is the maximum number of bits necessary to represent a
node's state throughout any execution. Note that the computation enabling a node to update its current state to a new state may consume more space, which is not accounted for the space complexity of an algorithm, which focuses solely on the amount of data that each node has to store for encoding its current state in the execution of the algorithm, as these are the data that are exchanged between nodes. 

\subsubsection{Self-Stabilization}

The state model \cite{Dijkstra74} is one typical model for the design of \emph{self-stabilizing} algorithms.
A self-stabilizing algorithm is an algorithm that must eventually produce a correct output \emph{regardless of the initial
configuration  of the system}. In particular, this fault-tolerance paradigm models transient failures in which some of the nodes' state might be corrupted. 
Note that self-stabilization  assumes that solely the \emph{state} of a node can be corrupted. In particular, the
program's code as well as the node's identifier are not corruptible (including the range $N$ of identifiers). Stated differently, given a set of  configurations referred to as \emph{legitimate}, any execution of a self-stabilizing 
algorithm starting from any
 initial configuration must allow the network 
to eventually return to a legitimate configuration (convergence property), and to remain in legitimate configurations (closure property), possibly moving from one legitimate configuration to another. A  self-stabilizing algorithm is \emph{silent} if all executions are finite. 

\subsection{Low Treedepth Coloring and Bounded Expansion}

\subsubsection{Treedepth and Low Treedepth Coloring}

For any $d\geq 0$, a graph $G$ has \emph{treedepth} at most~$d$ if the $n$ vertices of $G$ can be embedded onto an $n$-node rooted forest $F$ of depth at most~$d$ such that, for any edge of $G$, one of its end-points is mapped to an ancestor  of the image of its other end-point in $F$. In other words, for every edge $\{u,v\}$ of $G$, either the image of $u$ is the ancestor of the image of $v$ in $F$, or vice versa. The treedepth of $G$ is the minimum $d$ such that such a forest exists. It is denoted by $\td(G)$. Intuitively, graph classes of bounded treedepth, i.e., graph classes $\mathcal{G}$ for which there exists $d\geq 0$ such that $\td(G)\leq d$ for every $G\in\mathcal{G}$, are well amenable to dynamic programming using the trees of the forest~$F$, performing in a number of rounds proportional to the depth $d$ of~$F$. 

A graph class $\mathcal{G}$ admits a  \emph{low treedepth coloring} if there exists a function $f:\mathbb{N}\to \mathbb{N}$ such that, for every positive integer~$p$, the vertices of every graph $G\in\mathcal{G}$ can be properly colored  using $q=f(p)$ colors, i.e., colors in $[q]=\{1,\dots,q\}$, such that, for every set $S\subseteq [q]$ of at most $p$ colors,  the subgraph $G[S]$ of $G$ induced by the vertices with colors in $S$ satisfies $\td(G[S])\leq |S|$. 
The classes of graphs admitting a low treedepth coloring have been characterized as the graph classes of \emph{bounded expansion}.

\subsubsection{Bounded Expansion} 

A graph class $\mathcal{G}$ has bounded \emph{expansion}~\cite{NesetrilM05, NesetrilM06} if there exists a function $f:\mathbb{N}\to\mathbb{N}$ such that, for any $G\in \mathcal{G}$, and any $t\geq 0$, any graph $\widehat G$ obtained from $G$ by contracting a collection of vertex-disjoint subgraphs of radius at most~$t$, and deleting the remaining vertices, satisfies 
$
|E(\widehat G)|/|V(\widehat G)|\leq f(t).
$
That is, the average degree remains bounded even after performing local contractions. For instance, the class of graphs with maximum degree~$\Delta$ has bounded expansion, as contracting subgraphs of radius at most~$t$ results in vertices of degree at most $\Delta^{t+1}$. Planar graphs have even constant expansion $f(t)=6$ for every $t\geq 0$. 
As proved in~\cite{BndExpI08,NesetrilM06}, for every graph class~$\mathcal{G}$, 
\begin{equation}\label{eq:equivalence-exp-col}
    \mathcal{G} \; \mbox{has bounded expansion} \iff \mathcal{G} \; \mbox{admits a low treedepth coloring.}
\end{equation}
Note however that the function bounding the expansion may differ from the function bounding the number of colors. For instance, the best known function $f$ guaranteeing the existence of a $(p,f(p))$-treedepth coloring for graphs with maximum degree~$\Delta$ is $f(p)=(32\Delta)^2p$, and is $f(p)=O(p^3\log p)$ for planar graphs. 

\subparagraph{Remark.}

The following fact (see~\cite{BndExpI08,BndExpII08,nevsetvril2012characterisations,NesetrilOdM12}) explains our interest for graph classes with bounded expansion, and, equivalently, for graph classes admitting a low treedepth coloring.  These graphs classes include graphs with bounded maximum degree (i.e., maximum degree~$\Delta$, for arbitrary fixed $\Delta\geq 0$),  planar graphs, graphs of bounded genus,  graphs of bounded treewidth, graphs that exclude a fixed minor, graphs that exclude a fixed topological minor, graphs of bounded stack number, and, a.a.s., graphs drawn from $\mathcal{G}_{n,p}$ with $p=O(1/n)$. 
In other words, many of the classical graph classes of interest in the distributed computing literature have bounded expansion. 
\medskip

Crucially, not only it holds that graph classes with bounded expansion admit low treedepth colorings, but such a coloring can be computed efficiently in the standard \CONGEST model of distributed computing. 

\begin{theorem}[\Nesetril and Ossona de Mendez~\cite{NesetrilM16}]
\label{thm:NOdM}
    For every class of graphs $\mathcal{G}$ with bounded expansion $f:\mathbb{N}\to \mathbb{N}$, there exists a function $g:\mathbb{N}\to \mathbb{N}$ such that, for every integer \(p \geq 1\), there exists a \BCONGEST algorithm which, for every $n$-node graph $G\in \mathcal{G}$, computes a $(p,g(p))$-treedepth coloring of $G$ in $O(\log n)$ rounds.
\end{theorem}

\subsection{Checking Safety Properties}

As mentioned before,  an important consequence of Theorem~\ref{thm:NOdM} is that, for every graph class of bounded expansion, and for every connected graph~$H$, checking $H$-freeness, i.e., checking that the input graph $G$ in the class  does not contain $H$ as a (possibly induced) subgraph, can be done in $O(\log n)$ rounds in \BCONGEST (see \cite[Section~6]{NesetrilM16}). In fact, even marking all nodes belonging to an isomorphic copy of~$H$ can be done in  $O(\log n)$ rounds. 
This result has been recently extended in \cite{BlinFF+2026} for deciding any local first-order (FO) formula on graphs of bounded expansion. Recall that, in the FO logic of graphs, a graph property is expressed as a quantified logical sentence whose variables represent graph vertices, with predicates for equality and adjacency testing. For instance, the existence of twin nodes can be expressed as the FO formula\footnote{We implicitly assume that all variables refer to distinct vertices, hence avoiding explicitly stating predicates like $\neg(x=y)$ over and over in all the formulas.}
\[
\varphi = \exists x \exists y\; (x \neq y) \wedge \forall z 
\big(
(\mathsf{adj}(x,z)\land \mathsf{adj}(y,z))
\lor
(\neg\mathsf{adj}(x,z)\land \neg\mathsf{adj}(y,z))
\big ).
\]
An FO formula may have free variables. For instance, the formula
\[
\varphi(x)=\exists y\exists z (\mathsf{adj}(x,y) 
\land \mathsf{adj}(x,z) \land \mathsf{adj}(y,z))
\]
expresses the fact that $x$ belongs to a triangle. The formula $\psi=\neg\exists x \; \varphi(x)$ then expresses triangle-freeness. More generally, for every connected graph $H$, $H$-freeness can be expressed in FO. The formula $\varphi(x)$ is actually \emph{local} around~$x$ as its validity can be checked by solely inspecting vertices in the vicinity of~$x$.  

\subparagraph{Notation.} 
The fact that a graph $G$ satisfies a formula $\varphi$ is denoted by $G\models \varphi$, and the fact that a formula $\varphi(x)$ with one free variable is satisfied at a node $v$ of a graph $G$ is expressed as $G\models \varphi(v)$.

\begin{theorem}[Blin, Fomin, Fraigniaud, Gay, Golovach, Montealegre, Rapaport, Todinca \cite{BlinFF+2026}]
\label{thm:BFFGGMRT}
Let $\mathcal{G}$ be a class of graphs  of bounded expansion. 
\begin{itemize}
    \item For every local FO formula $\varphi(x)$ on graphs, there exists a \BCONGEST algorithm that, for every $n$-node network $G\in \mathcal{G}$, marks all vertices $v$ of $G$ satisfying $G\models \varphi(v)$, in $\cO(\log n)$ rounds.

    \item For every FO formula $\varphi$ on graphs, there exists a \BCONGEST algorithm that, for every $n$-node network $G\in \mathcal{G}$  of diameter~$D$, decides whether $G\models\varphi$, in $\cO(D+\log n)$ rounds.
\end{itemize}
\end{theorem}

Note that the simple FO property $\neg\exists x\exists y \; (\deg(x)=3)\land (\deg(y)=3)$, expressing that there are no two (distinct) nodes of degree~3 required $\Omega(D)$ rounds to be decided, even in \LOCAL (the variant of \CONGEST with unlimited message size), and even in trees. Hence, the additional term $O(D)$ cannot be avoided for general FO formulas. Here, $\deg(x)=3$ is the FO formula $\exists x'\exists x''\exists x''' \; \mbox{adj}(x,x')\land \mbox{adj}(x,x'')\land \mbox{adj}(x,x''')$.

\subparagraph{Remark.} 

Theorem~\ref{thm:BFFGGMRT} can be extended to FO formula on \emph{labeled} graphs, by adding a finite number of label predicates. For instance, given a finite set $L$ of labels, say $L=\{1,\dots,\ell\}$ for some fixed $\ell\geq 1$, one can set a boolean predicate $\mathsf{label}_\lambda(x)$ for every label $\lambda\in L$. By doing so, the fact that a vertex $x$ is labeled $\lambda$ can be merely expressed as 
\[
\mathsf{label}_\lambda(x) \land \neg \big(
\mathsf{label}_1(x) \lor \dots \lor 
\mathsf{label}_{\lambda-1}(x) \lor 
\mathsf{label}_{\lambda+1}(x) \lor \dots \lor
\mathsf{label}_\ell(x)\big). 
\]
In particular, for any fixed $\Delta$, any property expressed as a locally checkable labeling (LCL)~\cite{NaorS95} can also be expressed as a local FO formula on labeled graphs (of maximum degree~$\Delta$).

\subsection{Self-Stabilizing Low Treedepth Coloring, and Model Checking for FO}

Our main result is a self-stabilizing version of Theorem~\ref{thm:NOdM}. 

\begin{theorem}
\label{thm:main}
    For every class of graphs $\mathcal{G}$ with  expansion $f:\mathbb{N}\to \mathbb{N}$, there exists a function $g:\mathbb{N}\to \mathbb{N}$ such that, for every integer $p\geq 1$, there exists a silent self-stabilizing algorithm which, for every $n$-node graph $G\in \mathcal{G}$, computes a $(p,g(p))$-treedepth coloring of $G$. The algorithm is designed for the \emph{asynchronous state model} with an \emph{unfair scheduler}. It has round complexity $O(\log n)$, and space complexity $O(\log n)$ bits per node.
\end{theorem}

As for \CONGEST algorithms, Theorem~\ref{thm:main}  assumes that all nodes know a polynomial upper bound $N$ on the number of nodes in the $n$-node input graph~$G$. 
One major consequence of Theorem~\ref{thm:main} is  that all the model checking algorithms from~\cite{BlinFF+2026} can be adapted so that they can tolerate failures modifying the content of their variables, without increasing their time and space complexities.

\begin{corollary}
\label{cor:main}
Let $\mathcal{G}$ be a class of graphs  of bounded expansion. 
\begin{itemize}
    \item For every local FO formula $\varphi(x)$ on graphs, there exists a silent self-stabilizing algorithm that, for every $n$-node network $G\in \mathcal{G}$, marks all vertices $v$ of $G$ satisfying $G\models \varphi(v)$, in $\cO(\log n)$ rounds.

    \item For every FO formula $\varphi$ on graphs, there exists a silent self-stabilizing algorithm that, for every $n$-node network $G\in \mathcal{G}$  of diameter~$D$, decides whether $G\models\varphi$, in $\cO(D+\log n)$ rounds.
\end{itemize}
Both algorithms are designed for the asynchronous state model with an unfair scheduler, and both have space complexity $\cO(\log n)$. 
\end{corollary}

\section{Detailed Technical Survey of our Techniques}
\label{sec:summary-techniques}
Our self-stabilizing algorithm establishing Theorem~\ref{thm:main} is based on the algorithm from \NesetrilPOM designed for \BCONGEST. Making the latter self-stabilizing requires several important modifications that we detail in this section. Let us fix  a class of graphs $\mathcal{G}$ with bounded expansion, and let $p\geq 1$ be an integer. As in  \NesetrilPOM, our algorithm computes a $(p,c)$-treedepth coloring for a constant $c$ that depends only on $p$ and $\mathcal{G}$.

\subsection{Fraternal augmentation} 

The notion of \emph{fraternal augmentation} is at the core of the algorithm in \NesetrilPOM. Starting from the input graph~\(G=(V,E)\in\mathcal{G}\), the objective is to construct a series of graphs \(G_1, G_2, \dots, G_q\) on the same set of vertices as~\(G\). We set $G_1=G$. Given \(G_k=(V,E_k)\) for some \(k \in [q]\),  the edges of $G_k$ are oriented such that the resulting directed graph $\vec{G}_k=(V,\vec{E}_k)$ is acyclic, and each of its nodes has bounded in-degree. For $k>1$, the graph $G_k$ is constructed from the graphs $\vec{G}_\ell$, $1\leq \ell<k$, as follows. For any two vertices $u,v\in V$, there is an edge \(\{u,v\}\in E_k\) if and only if:
\begin{enumerate}
    \item for every \(\ell\in\{1,\dots,k-1\}\), \(\{u,v\} \not\in E_\ell\), and 
        \item there exists \(w \in V\) and \(\ell\in\{1,\dots,k-1\}\) such that \((u,w) \in \vec{E}_\ell\) and \((v,w) \in \vec{E}_{k-\ell}\).
\end{enumerate}
Graphically, we can represent condition~(2) as:
\begin{equation}\label{eq:uvwitness}
    u \xrightarrow{\ell} w \xleftarrow{k-\ell} v.
\end{equation}
The node \(w\) is said to be a \emph{witness} for the edge \(\{u,v\} \in E_k\).
Let \(\vec{G}_+\) be the union of all graphs \(\Directed{G}_k\), that is,  \(\vec{G}_+ = (V, \cup_{k=1}^q \Directed{E}_k)\). Finally, let \(\Directed{G}_0\) be the \emph{\(p\)-transitive closure} of \(\vec{G}_+\), i.e., there is an arc \((u,v)\) in \(\Directed{G}_0\) if and only if there is a path \(u \leadsto v\) of length at most \(p\) from $u$ to $v$ in \(\vec{G}_+\). Let \(G_0\) be the  underlying graph of \(\Directed{G}_0\). The key result on which the algorithm from \NesetrilPOM (and ours) is based is the following.

\begin{proposition}[\Nesetril and Ossona de Mendez \cite{NesetrilOdM12}]
\label{prop:coloring-G0-is-treedepth-coloring}
Any proper vertex $c$-coloring of \(G_0\) is a \((p,c)\)-treedepth coloring of \(G\).
\end{proposition}

The main difficulty for constructing $G_0$ comes from the fact that this graph, and all the graphs \(G_k\) for \(k \geq 0\), are ``virtual'' graphs, in the sense that they may contain edges that are not edges of~\(G\). As a consequence, two neighboring vertices in $G_0$ may not be able to communicate directly with each other, as they may not be neighbors in the communication graph~$G$. For computing a coloring of~$G_0$, communications between neighbors in \(G_0\) must be routed in~$G$. To that end, the communications between neighbors in every \(G_k\), \(k \in [q]\), must also be simulated in~$G$. The core of the algorithm from \NesetrilPOM is a simulation in $G$ of all communications occurring the different virtual graphs $G_0,\dots,G_q$. This simulation is also central in our algorithm, but, in addition, it must also be performed in a self-stabilizing manner. 

\subsection{Structure of the algorithm}

\begin{figure}[tb]
\centering\small
\begin{tikzcd}
\rbc 1 & \rorient 1 \arrow[l] & & \rbc 1 & \rorient 1 \arrow[l, double,-Stealth] \\
& & & & \rroute 2 \arrow[u]%\arrow[ul]
\\
\rbc 2 \arrow[uur] & \rorient 2 \arrow[l] & & \rbc 2 \arrow[ur] & \rorient 2
\arrow[l,double,-Stealth]%\arrow[u]
\\
& & & & \rroute 3 \arrow[u]%\arrow[ul]
\\
\dots \arrow[uur] & \dots \arrow[l] & & \dots \arrow[ur] & \dots
%\arrow[u]
\arrow[l,double,-Stealth] \\
& & & & \rroute q \arrow[u]%\arrow[ul]
\\
\rbc q \arrow[uur] & \rorient q \arrow[l] & & \rbc q \arrow[ur] & \rorient q
\arrow[l,double,-Stealth]%\arrow[u]
\\
\rtbc \arrow[ur] & \rcolor \arrow[l] & & \rdtbc %\arrow[u]
\arrow[ur] & \rdcolor \arrow[l,double,-Stealth] \\
\end{tikzcd}
\vspace*{-.8cm}\caption{Left: Dependencies between the procedures in \NesetrilPOM{}. Right: Dependencies between the (self-stabilizing) procedures in this
paper. In both cases, transitive arrows are omitted. Double arrows represent a stronger dependency: the correctness of \(\rorient k\) requires more than just the correctness of \(\rbc k\).}
\label{fig:lowtd:depend}
\end{figure}
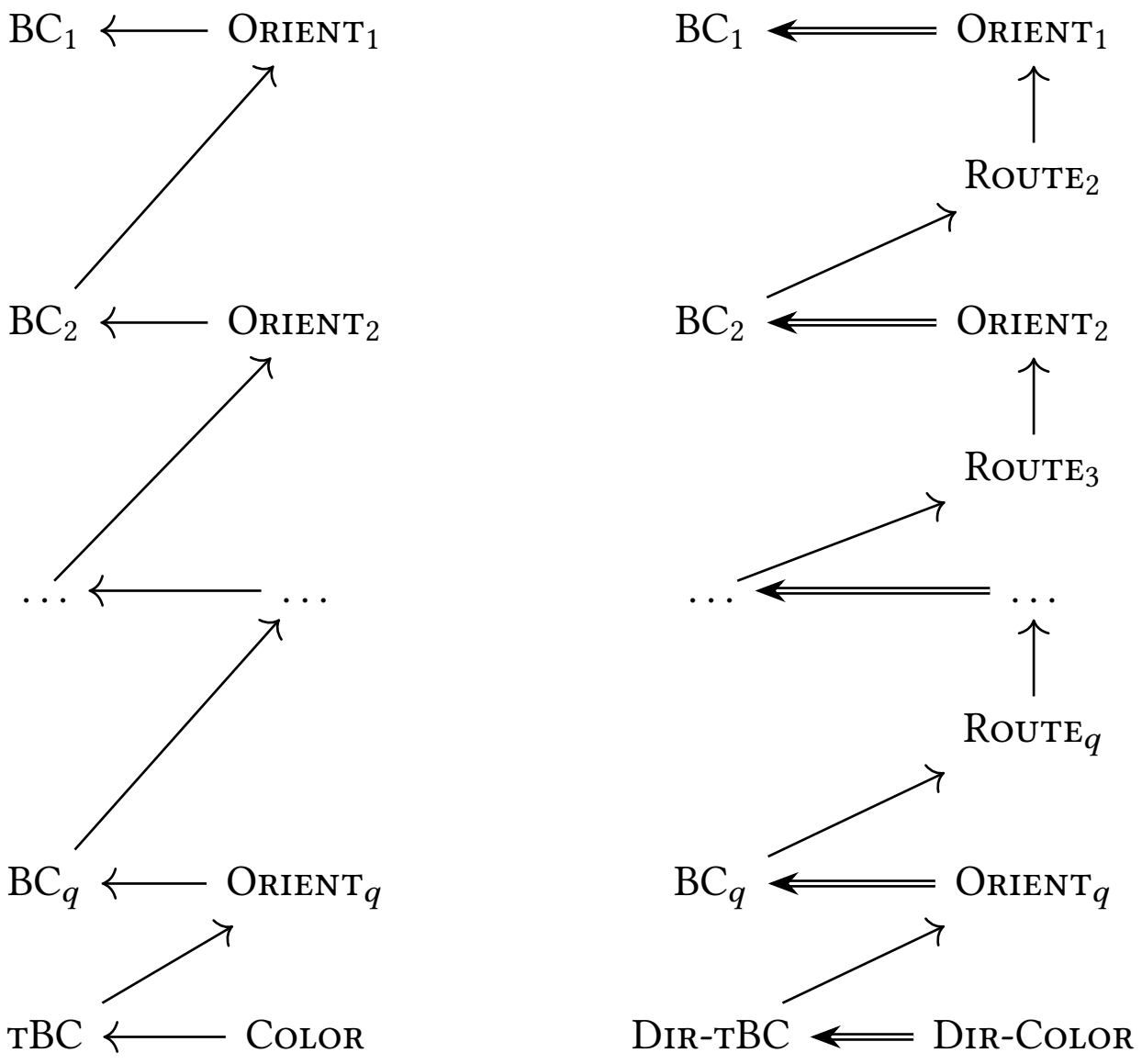

Several procedures are defined (by induction) in \NesetrilPOM. The dependencies between all these procedures are depicted in \Cref{fig:lowtd:depend}(left). For every \(k \in [q]\): 
\begin{itemize}
    \item Procedure \(\rbc{k}\) allows each node to broadcast a message to each of its neighbors in~\(G_k\);
    
    \item Procedure  \(\rorient k\) computes an acyclic orientation of \(G_k\) with bounded in-degree, resulting in \(\Directed{G}_k\); 
    
    \item  Procedure \(\rtbc\) (shorthand for ``transitive broadcast'') allows each node to broadcast a message to each of its neighbors in \(G_0\);
    
    \item Procedure \(\rcolor\) uses \(\rtbc\) for computing a proper coloring of \(G_0\). 
\end{itemize}
At a high level, the structure of our algorithm differs from the one in \NesetrilPOM in three important aspects  (see \Cref{fig:lowtd:depend}). 

First, we found out that the procedure \(\rtbc\) from \cite{NesetrilM16} is actually incorrect, as it may be the case that messages $M$ of size  \(|M|\gg\log n\) bits are send over some edges, violating the restriction imposed by the \CONGEST model (see Section~\ref{sec:lowtd:tbc} for more details). Luckily, this bug does not invalidate Theorem~\ref{thm:NOdM} as we were able to design a new broadcast procedure, \(\rdtbc\), to replace the procedure \(\rtbc\). Procedure \(\rdtbc\) restricts nodes to broadcast messages only to their out-neighbors in \(\Directed{G}_0\), as opposed to \(\rtbc\) which broadcasts messages to all neighbors in~\(G_0\). This modification forced us to adapt procedure \(\rcolor\) to account for the restricted communication capabilities of the nodes. Our new procedure \(\rdcolor\) solely requires directed communications along the arcs of \(\Directed{G}_0\), as allows \(\rdtbc\).

Second, for making the approach in \cite{NesetrilM16} self-stabilizing, we had to introduce a new procedure, \(\rroute k\), for every \(k \in [q]\). For each edge \(\{u,v\}\in E_k\), \(\rroute k\) selects a witness \(w\) satisfying Eq.~\eqref{eq:uvwitness} for some \(\ell < k\). This selection was implicitly performed by the procedure  \(\rbc{k}\) in the algorithm from \NesetrilPOM. Being able to tolerate transient failures however requires an explicit selection of the witness of an edge. To see why, let us assume that a node \(u\) is broadcasting a message in \(G_k\). A failure may result in an erroneous configuration in which different witnesses of a same edge \(\{u,v\} \in E_k\) co-exist, which may cause $v$ to receive more than one messages from $u$. Our procedure \(\rroute k\) allows a receiver $v$ to make an explicit choice between these messages. In this way, there is a consistent witness \(w\) throughout the execution of \(\rbc{k}\).

Third, our self-stabilizing version of routine \(\rorient k\) is significantly  more elaborated  than its \CONGEST version. As in \NesetrilPOM,   \(\rorient k\) uses an instance of the procedure \(\rbc{k}\). However, the message that is broadcast by a node \(v\in V\) typically depends on the messages that $v$ received from its neighbors \(u \in N_k(v)\) via the same broadcast, where \(N_k(v)\) denotes the neighbors of \(v\) in~\(G_k\). As a consequence, the input of the broadcast instance may be modified \emph{during the execution of the broadcast}. Some node \(u\in N_k(v)\) might thus receive an updated version of \(v\)'s message, which may cause $u$ to also modify its own message. Because of this cascading effect, we impose \(\rbc{k}\) to satisfy properties stronger than the simple fact that it is correct for a fixed input message. We impose that, even when the input message of a node \(v\in V\) is modified during its execution, its neighbors \(u \in N_k(v)\) will receive the updated message after at most \(k\) rounds of delay. This strong dependence is depicted as a double arrow in \Cref{fig:lowtd:depend}. A very similar situation occurs between \(\rdcolor\) and \(\rdtbc\).

\subsection{Distributed outputs} 

The output of low treedepth coloring is of constant size, as each node \(v\) just needs to output a color in a set of colors whose range depends only on the class $\mathcal{G}$ and the integer $p$, and not on the size $n$ of the input graph $G\in\mathcal{G}$. However, some of the procedures described above may have large outputs. For instance, for every node \(v\in V\), \(\rroute k\) outputs, among other things, the set \(N_k(v)\) of neighbors of \(v\) in \(G_k\). This set might be of size \(\Theta(n)\), and thus it cannot be stored explicitly at \(v\). 
For this reason, the outputs of our procedures at every node $v$ are \emph{distributed} among \(v\)'s neighbors in the graph \(G\). Nevertheless 
node \(v\) can still recover the output of the procedure by reading its neighbors' states. The feasibility of this mechanism is that the nodes receiving the largest amount of data are the nodes with the largest number of neighbors. We maintain this property for all procedures used in our algorithm.

More precisely, when describing any of our procedures, instead of defining an output variable \(\variable{out}v\) at each node \(v\), we design a function \(\Out v\) that, given as input the states of \(v\) and of all its neighbors, computes the output of the algorithm at~$v$. We show how to compose procedures with distributed outputs while keeping the space-complexity small.

Although the conceptual mechanism consisting to distribute the outputs among neighbors may seem straightforward at a first glance, it makes  the design and analysis of our procedures significantly harder. In particular, when composing several procedures with distributed outputs, it becomes increasingly difficult to figure out which data are stored at which nodes. This is because the output functions are recursively defined using the output functions of sub-procedures. The key idea is that there is no need to keep track of what each node stores, but only of what it can retrieve by reading its neighbors' states.

As an example, let us describe a simplified version of Procedure \(\rbc k\) (for \(k \geq 1\)), as described in \Cref{alg:bc-simpl}. 
\(\rbc 1\) simply stores the input message in a variable, and every node outputs the set of messages of its neighbors. For a better understanding of the algorithm, the output function has been denoted \(\bcmessages{v}\) rather than \(\Out{v}\). Throughout the paper, we will use different names for the output functions for distinguishing them, but the output function are systematically denoted in bold faces.

To describe \(\rbc k\) for \(k > 1\), recall that there is an edge \(\{u,v\}\) in \(G_k\) between two nodes \(u,v \in V\) if there is a witness \(w \in V\) such that Eq.~\eqref{eq:uvwitness} is satisfied.
(It is also required that \(\{u,v\}\) is not already an edge in some \(G_j\) for \(j<k\), but we omit this condition here, for simplifying the presentation.) The implementation of \(\rbc k\) is thus the composition of an instance of \(\rbc \ell\) with an instance of \(\rbc{k-\ell}\), for all \(\ell < k\). Node \(u\) sends its message \(M_u\) through the edge \(\{u,w\}\) of $G_\ell$, and \(w\) forwards it through the edge \(\{w,v\}\) of $G_{k-\ell}$. 
Note that no variables are defined explicitly in \(\rbc k\). Instead, a constant number of variables appear implicitly. Indeed, in Algorithm~\ref{alg:bc-simpl}, \(\down \ell v\) is a renaming (i.e., an alias) of the output function corresponding to the instance \(\rbc\ell\) at node $v$, applied on the same local messages. The function  \(\up \ell v\) is also an alias, for the output of the broadcast procedure \(\rbc{k-\ell}\). It is however applied to the messages that were previously sent via \(\rbc\ell\), and restricted to the constant number of in-neighbors \(N^-_{\ell}(v)\) of \(v\) in $\vec{G}_{\ell}$. We do not explain here how these in-neighbors are computed, but we emphasis  that their number is bounded. It follows that the broadcast procedure \(\rbc{k-\ell}\) is applied on a constant number of messages, each of logarithmic size.

\begin{algorithm}[htb]
\caption{Simplified version of \(\rbc k\), for \(k \geq 1\)}
\label{alg:bc-simpl}
\small
\vspace*{-.5cm}
\begin{multicols}{2}
\begin{algorithmic}[1]
	\Procedure{\(\rbc{1}\)}{\(M_v\)}
        \startalgo
		\State{\(\bcmsg v \gets M_v\)}
        \startout
		\ForAll{$id_u \in N(v)$}
        \State{\(\bcmessages v(u) := \bcmsg u\)}
		\EndFor
\EndProcedure
\\
\\
\\
	\Procedure{\(\rbc{k}\)}{\(M_v\)}
        \startalgo

		\ForAll{\(\ell = 1, \dots, k-1\)}
			\State{\(\down \ell v := \rbc{\ell}(M_v)\)}
			\State{\(\up \ell v := \rbc{k-\ell}(\down\ell v|_{N^-_{\ell}(v)})\)}
		\EndFor

        \startout
        \State{\(\bcmessages v := \displaystyle\bigcup_{\ell =1}^{k-1} \bigcup_{u \in N^+_{k-\ell}(v)} \up\ell v(u)\)}
	\EndProcedure

\end{algorithmic}
\end{multicols}
\end{algorithm}

\subparagraph{Examples.}

Let us have a closer look at \(\rbc 2\) and \(\rbc 3\):

\begin{description}
    \item[\(k=2\):] Each node \(v\) stores its own message (for the instance \(\down 1 v\)), and the message of each of its in-neighbors (for the instance \(\up 1 v\)). In particular, \(v\) does not store the list of its neighbors in \(G=G_1\) or \(G_2\). It does not store the messages received through \(\rbc 2\) either. 
    
    \item[\(k=3\):] \(\rbc 3\) is a composition of two instances of \(\rbc 1\) with two instances of \(\rbc 2\), the latter being in turn compositions of two instances of \(\rbc 1\), resulting in a total of six instances of \(\rbc 1\). As a consequence, each node stores explicitly six different messages, some of which containing sets of messages that were sent through \(\up \ell v\), and even sets of sets of messages. Indeed, a set of messages is sent through \(\up 1 v\), which is an instance of \(\rbc 2\), which itself sends a set of set of messages through its own \(\up 1 v\), and so on. Nevertheless, this apparent complexity of the execution of these procedures does not hinder the comprehension of the algorithm, whose description is very simple, neither does it complicate the proofs. Indeed, the correctness of a composition is a direct consequence of the correctness of each of its components.
\end{description}

\subsection{Proof of convergence} 

Procedure \(\rorient k\) needs particular care as far as establishing its convergence is concerned. Indeed, as we prove the convergence of our algorithm under an \emph{unfair} scheduler, as opposed to, e.g., a \emph{weakly fair} scheduler which activates every node infinitely often, some activatable nodes may never be activated by  an unfair scheduler. This hinders our proof capabilities because we cannot use arguments stating that once all nodes have been activated at least once, some progress has been made toward convergence (according to some given metric).
Therefore, our proof uses two different and complementary ideas. 

\begin{itemize}
    \item First, we prove the convergence of our algorithm by contradiction. That is,  we assume an infinite execution, and then consider the subset \(U\subseteq V\) of nodes \(v\in V\) which are activated infinitely often by the unfair scheduler in this execution. Without loss of generality, we can assume that only nodes \(v \in U\) are activated by the scheduler. This allows us to use the same kind of arguments as if the scheduler would be weakly fair. In particular, we show that, after each node \(u\in U\) is activated at least once, some progress has been achieved, i.e., the algorithm reaches a ``better'' configuration (to be detailed below, after we explain our second idea).

    \item Second, we use a convergence proof strategy by  \emph{partition}. Roughly, we partition the set of nodes \(V\) into sets \(V_1, \dots, V_m\), where \(m = \cO(\log n)\), such that the nodes in \(V_1\) stabilize first, which then allows the nodes in \(V_2\) to stabilize next, and so on. We show that, once the nodes in \(V_1, \dots, V_{\ell}\) have stabilized, it takes only a constant number of rounds for the nodes in \(V_{\ell+1}\) to stabilize. This way, we bound the convergence time of our algorithm by \(\cO(m)=\cO(\log n)\).
\end{itemize}

In fact, both ideas are used in conjunction. Indeed, although the proof by partition is sufficient to establish the desired bound on the convergence time of our algorithm, this proof is based on the assumption that the algorithm converges in the first place. To show convergence, we use the aforementioned proof by contradiction. 
Moreover, we measure the fact that our algorithm advances to a ``better'' configuration using a partition \(U_1, \dots, U_m\) of the set \(U \subseteq V\) of nodes that are activated infinitely often. Roughly, we show that, after the configuration advanced \(t\) times to a ``better'' configuration, the nodes in \(U_1, \dots, U_t\) won't be activated again. Some of the sets \(U_t\) might be empty, but this property is sufficient to guarantee that, after at most \(m\) ``advancements'', no nodes in \(U\) will ever be activated again. The latter contradicts the definition of \(U\), proving the convergence of our algorithm, and hence establishing Theorem~\ref{thm:main}.

\subsection{Proof of Corollary~\ref{cor:main}}

The marker algorithm in~\cite{BlinFF+2026} for deciding local FO formulas uses a constant number of applications of the low treedepth coloring algorithm from~\cite{NesetrilM16}  composed with some ad hoc procedures, each running in a constant number of rounds with space complexity $O(\log n)$ bits. As a consequence, a direct use of the transformer from~\cite{transformer24} applied to these ad hoc procedures, combined with our self-stabilizing version of the algorithm in~\cite{NesetrilM16} suffices to get a self-stabilizing variant of the marker algorithm in~\cite{BlinFF+2026}. 

The algorithm in \cite{BlinFF+2026} for deciding general FO formula is also based on the constant number of applications of the low treedepth coloring algorithm from~\cite{NesetrilM16}  composed with breadth-first search (BFS) traversals. It is therefore sufficient to compose our self-stabilizing low treedepth coloring algorithm with a self-stabilizing BFS traversal (see, \Unison) to get a self-stabilizing version of this model checking algorithm. 

\section{Concluding Remarks}
\label{sec:conclusion}

The main outcome of this paper is that a wide class of safety predicates (namely those expressible in the first-order logic of labeled graphs) can be efficiently monitored in a wide class of networks (namely those with bounded expansion), \emph{in a distributed fault-tolerant manner}, i.e., tolerating asynchrony and transient failures. This result considerably extends the applicability of the model-checking algorithm in~\cite{BlinFF+2026} without  increasing its round complexity, and preserving a space complexity enabling fast communications and the potential use of redundancy techniques.  

More generally, this paper provides one more evidence of intriguing parallels between the ability to sequentially decide certain logics of graphs (FO, MSO, etc.) in certain classes of graphs (bounded treewidth, bounded cliquewidth, bounded expansion, etc.) efficiently, and the ability to do so in the distributed setting, as demonstrated in, e.g., \cite{baterisna2025optimal,BlinFF+2026,CookKimMas25,FeuilloleyBP22,FominFMRT24,FraigniaudM0RT23}. By ``efficiently'', it is meant polynomial time in sequential computing, and polylogarithmic round or space complexity in \CONGEST or in the State model. It is not known whether these parallels are actually mere coincidences, or whether they are the symptoms of deeper connections between sequential and distributed computing yet to be discovered.  

As an instantiation of the quest aiming at a better understanding of the potential connections between sequential and distributed computing, it is known that the limit of sequential tractability for properties expressed in the first-order logic of graphs is the class of \emph{nowhere dense} graphs~\cite{GroheKS14}. Roughly, a graph class $\mathcal{G}$ is nowhere dense if, for every $r$, there exists $k$ such that, for every $G\in\mathcal{G}$, contracting subgraphs of radius $r$ into single nodes in $G$ does not yield the $k$-node clique~$K_k$. Nowhere dense classes 
includes the classes of graphs with bounded expansion, and the inclusion is strict. For instance, the class of graphs with girth greater than maximum degree is nowhere dense but does not have bounded expansion~\cite{NesetrilOdM12,Siebertz19}.
A way to test the true existence of parallels between the theory of sequential decision and the theory distributed decision may be to try to extend the results in~\cite{BlinFF+2026} ---~or the self-stabilizing extension presented in this paper~--- to the class of nowhere dense graphs.

%%%%%%%%%%%%%%%%%%%%%%%%%%%%%%%%%%
\newpage
\printbibliography
%%%%%%%%%%%%%%%%%%%%%%%%%%%%%%%%%%

%%%%%%%%%%%%%%%%%%%%%%%%%%%%%%%%%%
\newpage
\appendix
\centerline{\Large\bf A P P E N D I X}
%%%%%%%%%%%%%%%%%%%%%%%%%%%%%%%%%%

\section{Distributed outputs}
\label{sec:iopb}
\subsection{Input-Output Problems in the State Model}

We consider solving tasks in which each node \(v\) is given an input \(x_v\) taken from a fixed
set \(\Input\) of inputs, and must return an output \(y_v\) in a fixed  set \(\Output\) of outputs. The property to be satisfied by the collection of outputs may depend on the graph structure (e.g., coloring). A  task may be solved thanks to solving a sequence of subtasks, where the output produced by one subtask is used as input for the next subtask. Composing self-stabilizing algorithms is subtle as it must be guaranteed that the composition of two converging  algorithms does converge, which may not necessarily be the case. The composition of self-stabilizing algorithms has been thoroughly studied (see for example~\cite{dolev1993self}). Yet, our approach sheds new light on the matter, as the output \(y_v\) of some node \(v\) will be spread out among its neighbors for saving space, with the sole requirement that \(v\) must be able to recover $y_v$ by reading
its neighbors' states. 

Formally, an input-output task for a graph class \(\mathcal G\) is defined by an input set of values~\(\Input\), an output set of values~\(\Output\), and, for every \(G = (V,E) \in \mathcal G\), a map
\[
f_G: \Input^V \rightarrow \mathcal P(\Output^V).
\]
The map \(f_G\) describes, for each possible input configuration, the set of allowed output configurations. Note that the case where $f_G$ returns the empty set can be trivially taken into account by adding a ``wildcard'' output value \(\bot
\) that must be output by at least one node if the input is
erroneous. For instance, the task may be defined only for input values yielding a proper coloring of the graph. If the input does not satisfy this condition, then at least one node must output~$\bot$. With this convention, we can assume w.l.o.g.~that $f_G$ never returns the empty set.
An input-output task for a graph class \(\mathcal G\) is thus described as a tripple $(\Input,\Output,f)$ where $f=\{f_G\mid G\in\mathcal{G}\}$ satisfies that, for every $G=(V,E)\in\mathcal{G}$, and for every $x\in \Input^V$, $f_G(x)\neq\varnothing$.

\subsection{Algorithms with Locally Distributed Outputs}
\label{sec:iopb:computational}

For analyzing the composition of input-output tasks it is convenient for us to rephrase the state model as a model inspired from automata theory. Each node $v$ can be in any of the states taken from a finite set  \(\Sigma\), and the rules applied by \(v\) are
replaced by a transition function \(\Delta\) which computes the next state of
\(v\) as a function of its current state, the current states of its neighbors, and its input
\(x_v\in\Input\). 

Importantly, to formalize the fact that the output value of node $v$ might be
stored in a distributed fashion by \(v\)’s neighbors, we introduce an output
function \(\Out v\) that returns the output of \(v\) as a function of its current state, the current
states of its neighbors, and its input \(x_v\in \Input\). 

We thus define algorithms as a triple $(\Sigma,\Delta,\ali{out})$ where 
\(\Sigma\) is a \emph{state set}, \(\Delta\) is a \textit{transition function} that, for every node $v\in V$, returns a local transition function 
\[
\Delta_v:\Input\times \Sigma^{N[v]}\to \Sigma,
\]
and 
\(\ali{out}\) is an  \textit{output function} that, for every node $v\in V$, returns a local output function
\[
\Out v:\Input\times \Sigma^{N[v]}\to \Output.
\]
For a configuration \(\gamma \in \Gamma=\Sigma^V\),  we may abuse notation by 
writing \(\Delta_v(x_v,\gamma)\) whereas $\Delta_v$ actually applies to the restriction of $\gamma$ to the closed neighborhood $N[v]$ of~$v$.
A node $v$ with input $x_v$ and state $s_v$ is thus \emph{enabled} in configuration $\gamma$ whenever 
\(\Delta_v(x_v, \gamma)\neq s_v\). Given a global  input $x=(x_v)_{v\in V}$ and a configuration $\gamma=(\gamma_v)_{v\in V}$, we denote by \(\Enabled(x,
\gamma)\) the set of enabled nodes in configuration $\gamma$ with input~$x$. During a step starting from configuration $\gamma$, the (unfair) daemon must 
choose a non-empty set \(U\subseteq \Enabled(x,\gamma)\), and the states of the nodes are updated as
\[
\gamma'_v = \begin{cases}
\Delta_v(x_v, \gamma) & \text{if } v \in U \\
\gamma_v & \text{otherwise.}
\end{cases}
\]
When \(\gamma \rightarrow \gamma'\) is a step with input \(x\), we write
\(\gamma \xrightarrow{x} \gamma'\). Again, since we consider the unfair daemon, the only constraint is that  \(U\neq\varnothing\) when $\Enabled(x,\gamma)\neq \varnothing$.

An algorithm \(\mathcal{A}\) solves a task $(\Input,\Output,f)$ for a graph class $\mathcal{G}$ if, for every graph $G=(V,E)\in\mathcal{G}$, for every input vector
\(x\in\Input^V\), \(\mathcal{A}\)~outputs values in~\(f_G(x)\). That is, for every execution $(\gamma_t)_{t\geq 0}$ of
\(Alg\), there exists \(T\) such that: 
\[
\forall t\geq T, \left(\Out v(x_v, \gamma_t)\right)_{v\in V} \in f_G(x).
\]

\subsection{Composition of Algorithms with Locally Distributed Outputs}
\label{sec:iopb:composition}

Input-output problems can be composed in a natural way: the output of a first
problem is merely used as input for the second problem. More specifically, given a task $\Pi=(\Input, \Output,f)$ for a graph class $\mathcal{G}$, and another task  $\Pi'=(\Output, \Output',f')$ for the same class~$\mathcal{G}$, one can define the task $\Pi'\circ \Pi$ as the task $\Pi''=(\Input, \Output',f'')$ where, for every $G=(V,E)\in\mathcal{G}$, and for every $x \in \Input^V$, 
\[
f''_G(x) = \bigcup_{y \in f_G(x)} f'_G(y).
\]
Let us now consider an algorithm \(\mathcal{A}= (\Sigma,\Delta,\ali{out})\) solving
$(\Input, \Output,f)$, and  an algorithm \(\mathcal{A}'= (\Sigma',\Delta',\ali{out}')\) solving
$(\Output, \Output',f')$. 
The algorithm $\mathcal{A}''=\mathcal{A}' \circ \mathcal{A}$ for $(\Input, \Output',f'')$ is defined as  $\mathcal{A}''=(\Sigma'',\Delta'',\ali{out}'')$ where \(\Sigma'' = \Sigma\times\Sigma'\), and, at node $v$,
\[
\Delta''_v (x_v, \gamma'') =
\big(\Delta_v(x, \gamma),\;
\Delta_v'(\Out v(x_v, \gamma), \gamma')\big)
\]
where \(\gamma\) is the projection of \(\gamma''\) on \(\Sigma\), and \(\gamma'\) is the projection of \(\gamma''\) on \(\Sigma'\). Similarly, 
\[
\Out['']v(x_v, \gamma'') = \Out[']v(\Out v(x_v, \gamma), \gamma').
\]
The following result plays a crucial role in this paper. It demonstrates the robustness of our definition of algorithms whose solution at every node is distributed among neighbors.  

\begin{lemma}
\label[lemma]{lem:model:composition}
Let \(\mathcal{A}\) be a silent self-stabilizing algorithm solving the task $\Pi=(\Input,\Output,f)$ in a class of graph~$\mathcal{G}$, and let \(\mathcal{A}'\) be a silent self-stabilizing algorithm solving the task $\Pi'=(\Output,\Output',f')$ in the same class~$\mathcal{G}$. Then  $\mathcal{A}''=\mathcal{A}' \circ \mathcal{A}$ is a silent self-stabilizing algorithm solving the task  $\Pi''=\Pi'\circ \Pi$.
Moreover, if \(\mathcal{A}\) runs in \(T\) rounds, and \(\mathcal{A}'\) runs in \(T'\) rounds, then \(\mathcal{A}''\) runs in \(T+T'\) rounds.
\end{lemma}

\begin{proof}
Let us define a \emph{weak execution}
as an execution in which the daemon may choose to activate nodes that are not enabled.
All executions are thus weak executions. We have that all executions are finite if and only
if all infinite weak executions are eventually constant, i.e., the configuration of the network remains the same.

Let \(x\in \Input^V\), and let us 
consider a weak execution \((\gamma''_t)_{t\geq 0}\) of $\mathcal{A}''=\mathcal{A}' \circ \mathcal{A}$ with input \(x\).
For every $t\geq 0$, let \(\gamma_t\) (resp., $\gamma'_t$) be the projection of \(\gamma''_t\) on \(\Sigma\) (resp., on \(\Sigma'\)). The sequence $(\gamma_t)_{t\geq 0}$ is a
weak execution of \(\mathcal{A}\) with input \(x\). Since \(\mathcal{A}\) is silent, there
exists some \(T\geq 0\) such that $\gamma_t=\gamma_T$ for every $t\geq T$. Now,  $(\gamma'_{T+t})_{t\geq 0}$ is a weak
execution of \(\mathcal{A}'\) with input \(y\in \Output^V\) defined as
\[
y_v = \Out v(x_v, \gamma_T)
\]
for every node~$v$. 
Since \(\mathcal{A}'\) is silent, this weak execution is eventually constant. It follows that
all weak executions of \(\mathcal{A}'\circ \mathcal{A}\) with input \(x\) are eventually
constant, which implies \(\mathcal{A}'\circ \mathcal{A}\)  is silent.

To check that \(\mathcal{A}'\circ \mathcal{A}\) does solve \(\Pi'\circ \Pi\),
it is sufficient to check that the output of \(\mathcal{A}'\circ \mathcal{A}\) on the final configuration \(\gamma''\)
of any execution with input \(x\) is valid. Let \(\gamma\) be the final
configuration of an execution of \(\mathcal{A}\) with input \(x\). We have 
\(\ali{out}(x, \gamma) \in f_G(x)\). Let \(\gamma'\) be the final configuration of an
execution of \(\mathcal{A}'\) with input \(\ali{out}(x,\gamma)\). By definition of the composition, we have
\[
\ali{out}'(\ali{out}(x,\gamma), \gamma')\in f'_G(\ali{out}(x,\gamma)).
\]
It follows that 
\[
\ali{out}''(x, \gamma'') = \ali{out}'(\ali{out}(x,\gamma),\gamma')\in f'_G\circ f_G(x),
\]
as desired. 

It just remain to prove the claimed bound on the round complexity of \(\mathcal{A}''\). Let $(\gamma''_t)_{t\geq 0}$ be an execution of  of \(\mathcal{A}''\).
The projection on
\(\Sigma\) of any round of this execution contains at least one round of \(\mathcal{A}\).
As a consequence, the (weak) execution $(\gamma_t)_{t\geq 0}$  of \(\mathcal{A}\)
runs in \(T\) rounds. From then on, since \(\ali{out}(x, \gamma_t)\) is
constant, the projection $(\gamma'_{T+t})_{t\geq 0}$  is a (weak)
execution of \(\mathcal{A}'\) which runs in \(T'\) rounds. Moreover, since
\(\gamma_{T+t}\) is constant for any $t\geq 0$, the rounds of \(\mathcal{A}'\circ \mathcal{A}\) match
exactly those of \(\mathcal{A}'\). So, $\mathcal{A}''$ runs in $T+T'$ rounds in total. 
\end{proof}

\subsection{Notations}

When describing our algorithms, we use different notations and fonts  to symbolize the differences between variables, output functions, and composite procedures.
\begin{itemize}
\item Procedure names are written with small caps: e.g.,  \(\routine{myRoutine}\).

\item Physical variables at a node \(v\) are denoted \(\variable{myVar} v\), where \(\vari{myVar}\) is the name of the variable. Variable assignation in an algorithm is denoted \(\variable{myVar} v \gets value\). The value of such a variable in a configuration \(\gamma\) is denoted \(\variable{myVar}v^\gamma\). When considering an execution \((\gamma_t)_{t\geq 1}\), we may write \(\variable{myVar}v^t\) instead of \(\variable{myVar}v^{\gamma_t}\).

\item The second part of each algorithm's description specifies the output function. We give each output function a specific name that is typeset the same as \(\Out v\). The definition of each of these functions use the symbol \(\Out v := value\) to underline the fact that this operation ``$:=$'' is not a variable assignation~``$\leftarrow$''.

\item When describing compositions, we also need to give a new name, also referred to as an alias, to the output function of each composite procedure. Indeed, we'll often compose several instances of the same procedure. We use the same notations as for the output function, except that we specify which composite procedure is used, and what is given as input to this procedure in the following way: \(\alias{myAlias}v := \routine{myRoutine}(input)\).
\end{itemize}

\section{Acyclic Orientation of Degenerate Graphs}
\label{sec:orientation}

The notion of expansion is closely related to the notion of \emph{degeneracy}.
Recall that an $n$-node graph \(G=(V,E)\) is \(C\)-degenerate for some $C\in\mathbb{N}$ if there exists an ordering
\(v_1, \dots ,v_n\) of its nodes such that, for every \(i \in [n]\), \(v_i\)~has
at most \(C\) neighbors in \(\{v_1, \dots, v_{i-1}\}\). Such an ordering is called a \emph{peeling order}. For every graph class 
\(\mathcal G\) of bounded expansion, there exists $C$ such that every graph in \(\mathcal G\) is \(C\)-degenerate. As we shall see in
\Cref{sec:lowtd}, this property extends to graphs obtained by performing the so-called \emph{fraternal augmentation}. The latter is a key tool in the algorithm of \cite{NesetrilM16}, and to our algorithm as well (see \Cref{sec:lowtd}).
In the centralized setting, there is a simple algorithm that orient the edges of any \(C\)-degenerate
graph \(G\) in such a way that each node of the resulting graph \(\vec{G}\) has in-degree
at most~\(C\). 
The algorithm starts by computing a peeling order \(v_1, \dots, v_n\) of~$G$ by iteratively removing nodes of degree at most \(C\), and then each edge \(\{v_i, v_j\}\) with \(i<j\) is directed \(v_i \rightarrow v_j\). There is a distributed analog of this algorithm in the \CONGEST model running in \(\cO(\log n)\)  rounds, as established in~\cite{NesetrilM16}.

For recalling the algorithm in~\cite{NesetrilM16}, let us denote by \(\Delta^-(\vec{G})\) the maximum in-degree of \(\vec G\). We have \(\Delta^-(\vec G)\leq C\) for $C$-degenerate graphs, but the algorithm relaxes the constraint to \(\Delta^-(\vec G)\leq 4C\). (In fact, the algorithm can be generalized to
\(\Delta^-(\vec G)\leq 2(1+\varepsilon)C\) but we choose \(\varepsilon=1\) for simplifying the presentation.) The algorithm
relies on the following simple but key observations. First, in a \(C\)-degenerate graph \(G=(V,E)\), the
average number of edges \(|E|/|V|\) is at most~$C$, and thus the average degree is at most~$2C$. Second, by Markov's inequality, at least \(|V|/2\) nodes have
degree at most~\(4C\). So, the algorithm merely consists to remove the vertices of degree at most~\(4C\) from the graph, iteratively. 
Since the number of vertices is halved at each iteration, this ``peeling'' performs in a logarithmic
number of rounds. The edges are then oriented from nodes that were removed last to nodes that were
removed first (with ties broken thanks to the nodes identifiers). 

This section is devoted to proving that this approach can be implemented in a self-stabilizing manner.

\begin{theorem}\label{thm:orient}
    Let \(C\in \N\). There is a silent self-stabilizing algorithm that, for every \(C\)-degenerate
    graph~\(G\), orients ~the edges of \(G\) in such a way that the resulting graph \(\vec{G}\) satisfies
    \(\Delta^-(\vec G) \leq 4C\). More specifically, each node gets \(C\) as input, and outputs the list of its in-neighbors in~$\vec G$.
    The algorithm runs in \(\cO(\log n)\) rounds in $n$-node graphs, and has space complexity \(\cO(\log n)\) bits at each node.
\end{theorem}

The remaining of the section is dedicated to the proof of \Cref{thm:orient}. Our algorithm is described as \Cref{alg:orient}. Let $G=(V,E)$ be the input graph, and let $n=|V|$. 
Let \(q = \lfloor\log n\rfloor\). Our algorithm computes a partition
\(V_1, \dots, V_q\) of \(V\) such that, for every $k\in [q]$, every node in \(V_k\) has at most \(4C\) neighbors in
\(V_k \cup \dots \cup V_q\). We define \(V_1, \dots, V_q\) inductively as follows. Recall that $N(v)$ denoted the open neighborhood of $v$ in~$G$, i.e., its set of neighbors in the graph. For $k=1,\dots,q$, we set 
\[
V_k = \Big\{ v \in V \smallsetminus \bigcup_{i=1}^{k-1} V_i :  
\Big |N(v) \cap \Big ( V \smallsetminus \bigcup_{i=1}^{k-1} V_i \Big )\Big | \leq 4C \Big \}.
\]
As mentioned above, by Markov's inequality, each set \(V_k\) contains at least half the remaining nodes, which is why, with \(q = \lfloor\log n\rfloor\), \(V_1, \dots, V_q\) form a partition of~\(V\). Recall that the model assumes that each node knows a linear upper bound on \(\log n\), so the nodes may not know~$q$, but they know some value $m$ satisfying $q\leq m\leq O(q)$.

In our algorithm, each node \(v\) maintains a single variable \(\Part v\), which will ultimately store the index $k$ of the set \(V_k\) containing~\(v\). 
When activated, node \(v\) sets \(\Part v\) to the smallest index \(p\)
such that \(v\) has at most \(4C\) neighbors \(u\) such that \(\Part u \geq p\).
Moreover, all edges \(\{u,v\}\) are oriented according to the lexicographic order on the pairs \((\Part v, \Id{v})\) from the larger pair to the smaller pair, where $\Id{v}$ denotes the identifier of~$v$.
Each node \(v\) outputs a set \(\inNeigh v\) containing the identifiers of its in-neighbors. \Cref{alg:orient} summarizes this algorithm. 

\begin{algorithm}
\caption{Bounded In-Degree Acyclic Orientation of a \(C\)-Degenerate Graph}
\label{alg:orient}
\begin{algorithmic}[1]
	\Procedure{\(orient_1\)}{\(C\)}
		\State{\(\Part v := \min\Big\{m, \; 
        \min\big\{p \in \N :
			|\{u \in N(v), \Part u \geq p\}| \leq 4C\big\}\Big\}\)}
		\State{\(\inNeigh v := \big\{u \in N(v) : 
            (\Part v < \Part u) \vee
			\big((\Part v = \Part u) \wedge (\Id{v} < \Id{u})\big)\big\}\)}
	\EndProcedure
\end{algorithmic}
\end{algorithm}

Our proof of the convergence of \Cref{alg:orient} revolves around the following.
For the sake of contradiction, let us assume that there exists an infinite execution $\gamma=(\gamma_t)_{t\geq 0}$ of the
algorithm. Then, let  \(U\subseteq V\) be the set of vertices that are
activated infinitely often during this execution. Any suffix of an execution is an execution, thus without loss of generality we may assume that only vertices in \(U\) are activated in \(\gamma\).
Let us partition \(U\) into sets \(U_1, \dots, U_m\), analog to the sets \(V_1, \dots, V_q\). We shall prove that the variables  \(Part_v\)  of the nodes \(v\in U\) stabilize progressively,
starting from the nodes in~\(U_1\),  ending to the nodes in~\(U_q\), which will yield the desired contradiction. For every \(1\leq k < m\), let 
\[
U_k = \Big\{ v \in U \smallsetminus \bigcup_{j=1}^{k-1} U_j :  
\Big|\Big\{u \in N(v) : 
\Big(u \in U \smallsetminus \bigcup_{j=1}^{k-1} U_j \Big)
\vee \Big( (u \not\in U) \wedge (\Part u^0 \geq k)\Big)
\Big\}\Big| \leq 4C \Big\},
\]
where \(\Part v^t\) denotes the value of \(\Part v\) in configuration \(\gamma_t\), and thus, \(\Part u^0\) is
the initial state of node \(u\) in the execution \(\gamma\),
which can be any value in $\{1,\dots,m\}$ as self-stabilization assumes arbitrary initialization of the variables. 
For \(k=m\), we simply set
\[
U_m = U \setminus \bigcup_{j=1}^{m-1} U_j.
\]
Note that if \(U=V\) then this partition of the nodes coincides with the partition \(V_1, \dots, V_q\). For \(U\subsetneq V\),
the intuition is that, as the nodes \(u \in V\setminus U\) are not activated, then the
nodes \(v \in U\) perpetually read the initial values \(\Part u^1\) of these nodes \(u \in V\setminus U\). For this reason,
the nodes \(v \in U\)  act as if the nodes \(u\in V\setminus U\) were indeed in \(U_{\Part u^1}\).

For some fixed \(U \subseteq V\), we define the notion  of \emph{\(U\)-rounds}, analogously to the notion of \emph{rounds}, that is,  during a
\(U\)-round, every enabled node node in \(U\) must be either activated, or disabled (no conditions are imposed on the nodes in \(V \setminus U\)). More specifically, the \emph{\(U\)-round} of $\gamma$ starting at time step \(t\) is
the smallest (possibly infinite) subsequence \(\gamma_t, \dots,\gamma_s\) of $\gamma$ such that for
each \(v \in U \cap \Enabled(x,\gamma_t)\), either \(v\) is activated by the daemon at
some point during time steps $t,\dots,s$, or there is a configuration
\(\gamma_i\), $t\leq i\leq s$ such that \(v \not\in \Enabled(x, \gamma_i)\). Note that \(U\)-rounds coincide with rounds when  \(U = V\).
We count \(U\)-rounds as we count rounds, that is, the first \(U\)-round
is the \(U\)-round \(\gamma_0, \dots, \gamma_{t_1}\) starting at step \(0\), and the \((i+1)\)-th
\(U\)-round is the \(U\)-round \(\gamma_{t_i}, \dots, \gamma_{t_{i+1}}\) starting at step \(t_i\). However, we will aussi make use of \(U\)-rounds that start at an arbitrary time \(t\), not necessarily synchronized with the times \(t_i\).
Note that, for finite executions \(U\)-rounds may be empty because 
if no nodes are activatable in \(\gamma_t\), then the \(U\)-round starting at \(\gamma_t\) contains
only~\(\gamma_t\). In particular, when counting \(U\)-rounds, all subsequent
\(U\)-rounds also start at \(\gamma_t\), and are also empty. 

\begin{lemma}\label{lem:u-round}
    Let \(\mathcal A\) be an algorithm running on some input set $\Input$, with transition function \(\Delta\).
    Let $\gamma=(\gamma_t)_{t\geq 0}$ be an execution of \(\mathcal A\) in some graph $G=(V,E)$ on some input~$x\in \Input^V$. Let $U\subseteq V$ be a non-empty set of nodes, and let \(\gamma_t, \dots, \gamma_{t'}\)
    be a (finite) \(U\)-round of $\gamma$. For every \(v \in U\), there exists a time step \(t_v \in [t, t']\) such that
    $
    \gamma_{t'}(v) = \Delta_v(x, \gamma_{t_v}).
    $
\end{lemma}

\begin{proof}
    Let \(v \in U\). During the \(U\)-round \(\gamma_t, \dots, \gamma_{t'}\), node $v$ is either activated
    or disabled. If it is activated, then it suffices to set \(t_v\) as the last time step at which \(v\) was
    activated during the \(U\)-round. With this setting, we have
    \[
    \gamma_{t'}(v) = \gamma_{t_v+1}(v) = \Delta(x, \gamma_{t_v}).
    \]
    Otherwise, there exists some time step \(t_v \in [t, t']\) at which \(v\) is disabled, i.e.
    \(\Delta_v(x,\gamma_{t_v}) = \gamma_{t_v}(v)\). Since \(v\) is not activated during the \(U\)-round,
    we have
    \[\gamma_{t'}(v) = \gamma_{t_v}(v) = \Delta_v(x,\gamma_{t_v})\]
    In both cases, the claimed equality holds. 
\end{proof}

The notion of \(U\)-round is particularly relevant when considering executions in which only nodes
in \(U\) are activated. When that is the case, the following lemma proves that the nodes in
\(U_1, \dots, U_m\) stabilize.

\begin{lemma}\label{lem:orientation:partition}
    Let \(\gamma=(\gamma_t)_{t\geq 0}\) be an execution of \Cref{alg:orient} in a graph $G=(V,E)$, in which only nodes in \(U\)
    are activated.
    For every $1\leq k<m$, and for every time step \(t\) occurring after at least \(k\) \(U\)-rounds, we have that, for every $v \in U$, 
    \[
    v \in U_k \iff \Part v^t = k.
    \]
\end{lemma}

\begin{proof}
    By induction on \(k\). The base case \(k=1\) admits the same proof as the cases \(k>1\). Let \(k < m\), and let us assume that the property holds for all \(j\in\{1,\dots,k-1\}\).
    Let \(t\) be a time step occurring after at least \(k-1\) first \(U\)-rounds. Let \(t'\) be a time step occurring after the end of the \(U\)-round starting at time \(t\). 
    Let \(v \in U\). By Lemma~\ref{lem:u-round}, there exists a time \(t \leq t_v < t'\) such that
    \(\gamma_{t'}(v) = \Delta_v(x, \gamma_{t_v})\). In \Cref{alg:orient}, we have  
    \[
    \Part v^{t'} = \min\Big\{m, \; 
        \min\big\{p \in \N :
			|\{u \in N(v), \Part u^{t_v} \geq p\}| \leq 4C\big\}\Big\}
    \]
    This implies that
    \[
    \Part v^{t'} \leq k  \iff |\{u \in N(v) : \Part u^{t_v} \geq k\}| \leq 4C.
    \]
    By induction, for every \(j < k\), and for every \(u \in U\), 
    \[
    \Part u^{t_v} =j \iff u \in U_j.
    \]
    It follows that 
    \[
    \Part u^{t_v} \geq k \iff u \not \in \bigcup_{j=1}^{k-1} U_j.
    \]
    As a consequence, 
    \begin{align*}
        \Part v^{t'} \leq k  \iff & |\{u \in N(v), \Part u^{t_v} \geq k\}| \leq 4C \\
        \iff & \left|\left\{u \in N(v), \left(u \in U \wedge \Part u^{t_v} \ge k\right)
        \vee \left( u \not\in U \wedge \Part u^{t_v} \ge k\right)\right\}\right| \le 4C \\
        \iff & \Big|\Big\{u \in N(v), \big(u \in U \setminus\bigcup_{j=1}^{k-1} U_j\big)
        \vee \left( u \not\in U \wedge \Part u^{0} \ge k\right)\Big\}\Big| \le 4C \\
        \iff & v \in \bigcup_{j=1}^k U_j, 
    \end{align*}
    where the last equivalence follows from the  definition of~\(U_k\). Finally, since \(t'\) is a time step occurring after
    at least \(k-1\) \(U\)-rounds, we get by induction that
    \[
    \Part v^{t'} \leq k-1 \iff v \in \bigcup_{j=1}^{k-1} U_j.
    \]
    Therefore, 
    \[
    \Part v^{t'} = k \iff v \in U_k, 
    \]
    which completes the proof. 
\end{proof}

\begin{lemma}
\label{lem:1-convergence}
    \Cref{alg:orient} converges.
\end{lemma}

\begin{proof}
    For contradiction, let us assume that there exists an infinite execution \(\gamma=(\gamma_t)_{t\geq 0}\).
    Let \(U \subseteq V\) be the set of vertices that are activated infinitely often in that execution.
    We get that, after some time step~\(t\), only vertices in \(U\) are activated. Let us then consider the sub-execution
    \(\gamma'=(\gamma_{t+s})_{s\geq 0}\). Since nodes in \(U\) are activated infinitely often,
    there are infinitely many \(U\)-rounds in $\gamma'$. By Lemma~\ref{lem:orientation:partition}, after \(m-1\)
    \(U\)-rounds, all nodes \(v \in U\) satisfy that, for every \(j \in [m]\),
    \[
    v \in U_j \iff \Part v = j.
    \]
    In particular, all nodes \(v \in U\) have stabilized, a contradiction.
\end{proof}

\begin{lemma}
\label{lem:2-round-complexity}
    \Cref{alg:orient} converges in \(\lfloor \log n\rfloor\) rounds
    in $n$-node graphs with degeneracy~$C$. 
\end{lemma}

\begin{proof}
    Let \(U=V\).
    Since \Cref{alg:orient} converges, it has infinitely many \(U\)-rounds. These \(U\)-rounds coincide with normal
    rounds, and they are empty after some time step.
    By Lemma~\ref{lem:orientation:partition}, all nodes in \(U_1, \dots, U_q\) stabilize
    in \(q\) rounds. Since \(U_1, \dots, U_q\) coincide with \(V_1, \dots, V_q\), which is
    a partition of \(V\), this means that all nodes stabilize in \(q=\lfloor\log n\rfloor\) rounds.
\end{proof}

\begin{lemma}
\label{lem:3-correctness}
    \Cref{alg:orient} is correct.
\end{lemma}

\begin{proof}
    It is sufficient to prove that \Cref{alg:orient} computes an acyclic orientation of the input graph, with in-degree at most \(4C\).
    Since \Cref{alg:orient} produces an orientation induced by a (total) order on the nodes, it is necessarily acyclic.
    Recall that \(V_k\) is defined by
    \[
    V_k = \Big\{ v \in V \smallsetminus \bigcup_{i=1}^{k-1} V_i :  
    \Big |N(v) \cap \Big ( V \smallsetminus \bigcup_{i=1}^{k-1} V_i \Big )\Big | \leq 4C \Big \},
    \]
    and that the in-neighbors of a node \(v\) are defined by:
    \[
    \inNeigh v := \big\{u \in N(v) : 
            (\Part v < \Part u) \vee
			\big((\Part v = \Part u) \wedge (\Id{v} < \Id{u})\big)\big\}
    \]
    Moreover, by Lemma~\ref{lem:orientation:partition} applied with \(U=V\), once the algorithm has stabilized
    each node \(v \in V\) satisfies \(v \in V_{\Part v}\). Let \(v\in V\) and \(k\) such that \(v \in V_k\), then:
    \begin{align*}
        |\inNeigh v| &= \Big|\big\{u \in N(v) : 
            (\Part v < \Part u) \vee
			\big((\Part v = \Part u) \wedge (\Id{v} < \Id{u})\big)\big\}\Big| \\
        &= \Big|\big\{u \in N(v) : 
            (u \in \bigcup_{j=k+1}^q V_j) \vee
			\big((u \in V_k) \wedge (\Id{v} < \Id{u})\big)\big\}\Big| \\
        &\leq \Big|N(v) \cap \bigcup_{j=k}^q V_j\Big| \\
        &= \Big|N(v) \cap \Big ( V \smallsetminus \bigcup_{i=1}^{k-1} V_i \Big )\Big|\\
        &\leq 4C
    \end{align*}
    Where the last inequality follows from the definition of \(V_k\).
    We have proved that \(|\inNeigh v| \leq 4C\), and thus that the orientation has in-degree at most \(4C\).
\end{proof}

Lemmas~\ref{lem:1-convergence}, \ref{lem:2-round-complexity}, and~\ref{lem:3-correctness} establish  \Cref{thm:orient}.

\section{Self-Stabilizing Low Tree-Depth Coloring}
\label{sec:lowtd}

This section is dedicated to the proof of Theorem~\ref{thm:main}. The algorithm in~\cite{NesetrilM16}  computes a low-treedepth
decomposition of $n$-node graphs in \(\mathcal O(\log n)\) \CONGEST{} rounds, using
\(\mathcal O(\Delta\cdot\log n)\) space, where \(\Delta\) is the maximum degree in the graph.
In \Cref{sec:lowtd:nesetril-om}, we briefly recall the main tools used in this algorithm. In \Cref{sec:lowtd:structure},
we describe the general structure of our self-stabilizing algorithm (which uses only \(O(\log n\) local space).
\Cref{sec:lowtd:route,sec:lowtd:bc,sec:lowtd:orient,sec:lowtd:tbc,sec:lowtd:color} are each
dedicated to one of the subroutines of our algorithm.
In particular, \Cref{sec:lowtd:tbc,sec:lowtd:color}  detail correctness issues of some subroutines in the algorithm from \cite{NesetrilM16}, and show how to resolve them.

%\subsection{The algorithm of \Nesetril and Ossona de Mendez}
\subsection{Fraternal Augmentation}
\label{sec:lowtd:nesetril-om}

The notion of \emph{(transitive) fraternal augmentation}
is at the core of the distributed low-treedepth decomposition algorithm in \NesetrilPOM.
Fraternal augmentation is performed in directed graphs. It consists of adding edges between sibling nodes. Two nodes $u$ and $v$ are sibling if they have a common out-neighbor~$w$, i.e.,  \(u \rightarrow w \leftarrow
v\). The resulting graph is then acyclically oriented, and the process is repeated on the resulting digraph.  Formally, the process starts with the input graph \(G = (V,E)\), i.e., it sets $G_1=G$.
It then iteratively constructs a series of directed graphs \(\vec{G_1}, \dots,
\vec{G_q}\) on the same vertex set~\(V\), where \(q=2^{p-1}+2\) is a
 constant that  depends only on the target treedepth \(p\), as follows. 

Let us write \(u \xrightarrow{k} v\) if there is an arc \((u,v)\) in \(\vec{G_k}\). The sequence of graphs is constructed iteratively according to the following rule. There is an edge \(\{u,v\}\) in \(G_{k}\) if and only if
\begin{itemize}
\item for all \(\ell \in [k-1]\), there are no edges between \(u\) and \(v\) in
\(G_\ell\), and

\item there exists $w \in V$ and $\ell \in [k-1]$ such that 
\begin{equation}\label{eq:diagram-u-w-v}
    u \xrightarrow{\ell} w \xleftarrow{k-\ell} v.
\end{equation}
\end{itemize}
The edges of \(G_k\) are then oriented acyclically, resulting in \(\vec{G_k}\).

\emph{Transitive} fraternal augmentation extends fraternal augmentation as follows. Let \(\vec{G}^+\) be the digraph on the same set of vertices as $G$, and arc set equal to $\cup_{i=1}^qE(\vec{G}_i)$. 
Let \(\vec{G}_0\) be the \(p\)-transitive closure of \(\vec{G}^+\), i.e., there is
an arc \((u,v)\) in \(\vec{G}_0\) if there is a directed path
\(u \leadsto v\) from $u$ to $v$  in \(\vec{G}^+\) of length at most~\(p\). Let $G_0$ be the underlying graph of the directed graph~$\vec{G}_0$. We then use Proposition~\ref{prop:coloring-G0-is-treedepth-coloring}, which states that 
any proper coloring of \(G_0\) is a low-treedepth coloring of~\(G\).
Moreover, the graphs \(G_k\), $1\leq k\leq q$, inherit a bounded degeneracy property from~$G$.

\begin{proposition}[\Nesetril and Ossona de Mendez~\cite{NesetrilM16}]
For every \(G \in \mathcal G\), and every $k\in\{1,\dots,q\}$, the graph \(G_k\) has degeneracy at most \(C_k\), where \(C_k\)
is a constant that depends only on \(\mathcal G\) and~\(k\).
\end{proposition}

The latter property will allow us to use the algorithm from \Cref{sec:orientation} to orient every graph \(G_k\)
in such a way that each node has bounded in-degree.  There are  technical difficulties though, mostly
related to the fact that \(G_k\) is a virtual graph, and not a real communication network. To overcome this difficulty, \cite{NesetrilM16}~proceeds as follows. 
Recall the diagram of Eq.~\eqref{eq:diagram-u-w-v}
used to construct the sequence of graphs $G_1,\dots,G_q$. 
The node \(w\) will be the node responsible for the simulation
of the edge $\{u,v\}$ in~$G_k$. The bounded in-degree of the graphs bounds the number of 
diagrams involving~$w$, which has to simulate a constant number of edges only.
Overall, the algorithm in \cite{NesetrilM16} defines the following subroutines:
\begin{itemize}
\item For every $k\in\{1,\dots,q\}$, \(\rbc k(M)\) executes the broadcast of a message \(M\) in \(G_k\);
\item For every $k\in\{1,\dots,q\}$, \(\rorient k\) computes an acyclic orientation \(\vec{G}_k\) of~\(G_k\) such that every node has bounded in-degree in~\(G_k\);
\item \(\rtbc(M)\) executes the broadcast of a message \(M\) in the
\(p\)-transitive closure \(G_0\) of~\(\vec{G}^+\);
\item \(\rcolor\) computes a proper coloring of \(G_0\).
\end{itemize}

The procedures \(\rbc k\) and \(\rorient k\) are defined inductively on \(k\). Specifically,  
\(\rbc{k+1}\) depends on \(\rbc \ell, \rorient \ell\) for all \(\ell \in [k]\). Instead, 
 \(\rorient k\) depends on \(\rbc k\) only. \(\rtbc\) uses procedures $\rbc k$ and $\rorient k$ for all \(k \in [q]\). Finally, \(\rcolor\) uses
\(\rtbc\) only. These dependencies are summarized in Figure
\ref{fig:lowtd:depend}.

\subsection{General Structure of our Algorithm}
\label{sec:lowtd:structure}

There are two main differences between the structure of the original algorithm in~\cite{NesetrilM16} and the  structure of our self-stabilizing algorithm. First, we introduce a new procedure, called \(\rroute k\), for every $k\in [q]$ (see Section \ref{sec:lowtd:route}). The role of this procedure is to route messages, to be used in the broadcast procedures. 
Introducing new routing procedures is required in the self-stabilizing setting as 
some nodes may have erroneous states. For instance, a node \(v\) may receive different
messages \(M_u\) supposedly broadcast by some process~\(u\). Node 
\(v\) must then be able to decide which of these messages is the right one. This is the role of the procedures 
\(\rroute k\). The procedures \(\rbc k\) are then adapted using the self-stabilizing routing procedures (see Section \ref{sec:lowtd:bc}). On the other hand, the procedures \(\rorient k\)
are mostly kept as in~\cite{NesetrilM16}. However, the proof of the algorithm must be adapted
to the self-stabilizing setting (see \Cref{sec:lowtd:orient}).

Second, there is an error in the procedure \(\rtbc\) as described in
\NesetrilPOM. To circumvent this issue, we had to revisit that procedure in depth (see Section
\ref{sec:lowtd:tbc}). Our new procedure \(\rdtbc\) does send messages from $u$ to $v$ along \emph{forward} directed paths \(u \leadsto v\) of
length at most \(p\) in \(\vec{G}^+\). (Instead, the original procedure was also sending messages from $u$ to $v$
along \emph{backward} directed paths \(v \leadsto u\).) The procedure \(\rcolor\) is also adapted into a new routine \(\rdcolor\), for taking into
account the reduced capabilities of procedure~\(\rdtbc\) (see Section
\ref{sec:lowtd:color}).

As in \NesetrilPOM, our procedures are defined inductively, and they heavily depend on
each other. This leads to an extensive use of the compositional framework
presented in Section~\ref{sec:iopb:composition}. The dependencies between our procedures are summarized in
Figure~\ref{fig:lowtd:depend}. The main difference with \NesetrilPOM{} are the
addition of the procedures \(\rroute k\), which depend on \(\rroute\ell, \rbc \ell, \rorient\ell\) for all
\(\ell \in [k-1]\). Moreover, although \(\rorient k\) uses \(\rbc k\), we cannot directly use Lemma~\ref{lem:model:composition}
to prove the convergence of \(\rorient k\) by composition, because the input given to \(\rbc k\) depends on its own output, and so it does not fit in our compositional framework, as explained in Section~\ref{sec:summary-techniques}. The same issue arises between \(\rdcolor\) and \(\rdtbc\); it is represented by
double arrows in Figure \ref{fig:lowtd:depend}.

\Cref{tab:routines} summarizes the inputs and outputs of each of our procedures. The precise meaning of each input and output will be detailed in the description of the corresponding routine, this table is intended to be used as a reference for rest of the paper.

\begin{table}[h]
    \centering
    \begin{tabular}{|c|c|c|}
        \midrule[2pt]
        \textit{Procedures} & \textit{Inputs} & \textit{Outputs} \\
        \midrule[2pt]

        \(\rroute k\) &
        \(\forall \ell<k: \Neigh \ell v, \Route\ell v, \InNeigh \ell v\) &
        \(\Neigh{k} v, \Route{k}v\) \\
        \hline
        \(\rbc k\) &
        \(M_v, \Neigh kv, \Route kv\), and &
        \(\bcmessages v\) \\
        & \(\forall \ell<k: \Neigh \ell v, \Route\ell v, \InNeigh \ell v\) & \\
        \hline
        \(\rorient k\) &
        \(\Neigh kv, \Route kv,\) and &
        \(\InNeigh k v\) \\
        & \(\forall \ell<k: \Neigh \ell v, \Route\ell v, \InNeigh \ell v\) & \\
        \hline
        \(\rdtbc\) &
        \(M_v\) and &
        \(\bcmessages v\) \\
        & $\forall \ell\le q: \Neigh \ell v, \Route\ell v, \InNeigh \ell v$ &\\
        \hline
        \(\rdcolor\) &
        \(\forall \ell\le q: \Neigh \ell v, \Route\ell v, \InNeigh \ell v\) &
        \(\ali{color}_v\) \\
        \midrule[2pt]
    \end{tabular}
    \caption{Inputs and outputs of each of the procedures used in this paper}
    \label{tab:routines}
\end{table}

Let us now enter into the details of each procedure. We start in the next section with the procedures \(\rroute k\), for $1\leq k \leq q$.

\subsection{Self-Stabilizing Routing}
\label{sec:lowtd:route}

Recall that there is an edge
\(\{u,v\}\) in \(G_k\) if this edge does not exist in $G_\ell$ for any $\ell\in [k-1]$, and there is a ``witness'' \(w\) satisfying Eq.~\eqref{eq:diagram-u-w-v}
for some \(\ell \in [k-1]\).
For every $k\in\{1,\dots,q\}$, the procedure \(route_k\) returns two outputs at a node~$v$: 
\begin{enumerate}
    \item the set \(\Neigh{k}v\) of the identifiers of all the neighbors of \(v\) in \(G_k\), and 
    \item a function \(\Route{k}v\) that associates  to each identifier \(\Id u \in \Neigh{k}v\) the identifier \(\Id w = \Route{k}v(\Id u)\) of a node \(w\) witnessing of the existence of the edge $\{u,v\}$ in~$G_k$.
\end{enumerate}

When implementing \(\rbc{k}\), we will route the messages from \(u\) to \(v\) through \(w\) (where \(u\) and \(w\) are as in the definition of \(\Route{k}v\)).
As input, the procedure requires:
\begin{enumerate}
    \item for \(\ell \in [k-1]\), the outputs of \(\rroute \ell\), as described above;
    \item for \(\ell \in [k-1]\), the identifiers \(\InNeigh{\ell}v \subseteq \Neigh{\ell}v\) of $v$'s in-neighbors in \(\Directed{G_{\ell}}\) (this is the output of \(\rorient \ell\)).
\end{enumerate}
We define \(\OutNeigh{\ell}v = \Neigh{\ell}v \smallsetminus \InNeigh{\ell}v\) as the set 
of $v$'s out-neighbors in \(\vec{G}_\ell\), for all $\ell \in [k-1]$.
The procedure is detailed in Algorithm~\ref{alg:route}.
This algorithm is inspired
from the broadcast procedure in \NesetrilPOM, but is simplified thanks to the fact that
the routed messages are only identifiers of neighbors.

\begin{algorithm}[htb]
\caption{Routing Procedures for the Fraternal Augmentation}
\label{alg:route}
\begin{algorithmic}[1]
	\Procedure{\(\rroute 1\)}{}
        \startout
		\State{\(\Neigh{1}v := \{\Id u, u \in N(v)\}\)}
        \ForAll{$id \in \Neigh{1}v$}
		\State{\(\Route{1}v(id) := id\)}
		\EndFor
	\EndProcedure
\\
	\Procedure{\(\rroute k\)}{$\Neigh{\ell}v, \InNeigh{\ell}v, \Route{\ell}v$, for all  $\ell \in [k-1]$}\Comment{$1<k\leq q$}
        \startalgo
		\ForAll{\(\ell = 1, \dots, k-1\)}\label{ins:for-loop}
			\State{\(\routemessages \ell v := \rbc{k-\ell}(\InNeigh{\ell}v)\)}
		\EndFor
        \startout
		\State{\(\Neigh{k}v := \left(\bigcup_{\ell=1}^{k-1}
			\bigcup_{id \in \OutNeigh{k-\ell}v}
			\routemessages \ell v(id)\right) \smallsetminus
			\bigcup_{\ell=1}^{k-1} \Neigh{\ell}v\)}
        \ForAll{$id \in \Neigh{k}v$}
		\State{\(\Route{k}v(id) := \min \{id' \in \OutNeigh{k-\ell}v \mid
            \exists \ell \; id \in \routemessages \ell v(id') \})\)}
		\EndFor
	\EndProcedure
\end{algorithmic}
\end{algorithm}

\subparagraph{Remark.}

As described in Algorithm~\ref{alg:route}, each procedure \(\rroute k\) for $k>1$ uses a \emph{for} loop (see Instruction~\ref{ins:for-loop}). This must not be interpreted as a sequential loops but as a composition of \(k-1\) sub-procedures. In particular, each sub-procedure does not depend on the output of the other
ones. For that reason they can be executed in parallel.

\medskip

For finding the aforementioned witnesses $w$ of an edge $\{u,v\}$ of $G_k$, each node \(w\) broadcasts the list of \(w\)'s neighbors \(u \in N_\ell(w)\) to all its in-neighbors \(v \in N^-_{k-\ell}(w)\). Then, node \(v\) checks that \(w\) is indeed one of its out-neighbors in \(\vec{G}_{k-\ell}\).
If there are many possible witnesses, \(v\) chooses the one with smallest identifier among all possible 
witnesses.

\begin{lemma}
\label[lemma]{lem:lowtd:route}
For every $k\geq 1$, Procedure \(route_k\) converges in \(k-1\) rounds, and has space complexity
\(\mathcal O(\log n)\) bits at each node.
\end{lemma}

\begin{proof}
    The correctness of \(route_1\) is immediate. It converges in \(0\) rounds, and uses no memory.
    Let $k>1$, and let us assume that, for every \(\ell < k\), \(\rbc{\ell}\) is correct, and converges
    in \(\ell\) rounds --- we shall establish this result later, in Lemma \ref{lem:lowtd:bc}. Algorithm \ref{alg:route} is a
    composition of several independent broadcast procedures. Each of them converges in
    at most \(k-1\) rounds, and they are executed simultaneously. It follows that the composition of these procedures, and therefore the overall procedure \(\rroute k\) 
    converges in \(k-1\) rounds.
    Moreover, the algorithm uses no additional memory apart from the one used by the
    broadcast procedures. The set \(\InNeigh{\ell}v\) has bounded size, so the
    broadcast message has size \(\mathcal O(\log n)\). By \Cref{lem:lowtd:bc} each broadcast procedure
    uses only \(\mathcal O(\log n)\) bits of memory at each node.
\end{proof}

\subsection{Self-Stabilizing Fraternal Augmentation}
\label{sec:lowtd:bc}

For every $k\in [q]$, Procedure \(\rbc{k}\) executes the broadcast of a message in \(G_k\). That is, each node
\(v\) sends a message \(M_v\), and eventually receives the message \(M_u\) sent by each of its neighbors
\(u \in N_k(v)\). This will be use to emulate communication on the graph \(G_k\). Formally, the procedure outputs a function \(\bcmessages v\)
from \(\Neigh{k}v\) to the set of possible messages. As input, the procedure requires:
\begin{enumerate}
    \item the message \(M_v\) sent by \(v\);
    \item for all \(\ell \in [k]\), the outputs \(\Neigh \ell v\) and \(\Route \ell v\) of \(\rroute k\);
    \item for all \(\ell \in [k-1]\), the identifiers \(\InNeigh{\ell}v \subseteq \Neigh{\ell}v\) of $v$'s in-neighbors in \(\Directed{G_{\ell}}\) (this is the output of \(\rorient \ell\)).
\end{enumerate}
Since the values of each of these inputs may be erroneous, it might be
impossible to find an actual message for some \(u \in \Neigh{z}v\). This is for instance the case 
if \(\Route{k}v(u)\) points to a node that is not a witness of the edge $\{u,v\}$ in~$G_k$. When the procedure fails to find the message sent by some \(u \in \Neigh k v\), it outputs an
empty message~\(\bot\).
The algorithm is detailed in Algorithm \ref{alg:bc}. (As before, the \emph{for} loop must not be interpreted as a sequential loop, 
but as a parallel execution of sub-procedures.)

\begin{algorithm}[htb]
\caption{Simulation of \(G_k\), for \(k \geq 1\)}
\label{alg:bc}
\begin{algorithmic}[1]
	\Procedure{\(\rbc{1}\)}{\(M_v\)}
        \startalgo
		\State{\(\bcmsg v \gets M_v\)}
        \startout
		\ForAll{$id_u \in \Neigh{1}v$}
        \State{\(\bcmessages v(\Id u) := \bcmsg u\)}
		\EndFor
\EndProcedure
\\
	\Procedure{\(\rbc{k}\)}{\(M_v, \Neigh{\ell}v, \Route{\ell}v\) for \(\ell \in [k], \InNeigh{\ell}v\) for \(\ell \in [k-1]\)}
        \startalgo

		\ForAll{\(\ell = 1, \dots, k-1\)}
			\State{\(\down \ell v := \rbc{\ell}(M_v)\)}
			\State{\(\up \ell v := \rbc{k-\ell}\left((\InNeigh{\ell}v, \down\ell v
				|_{\InNeigh{\ell}v})\right)\)}
		\EndFor

        \startout
		\ForAll{\(u \in \Neigh{k}v\)}
            \State{\(\ali w := \Route k v(u)\)}
            \State{\(\ell := \min\{j  \in[1,k-1]\) such that \(\ali w \in \OutNeigh{k-j}v\}\)}
			\State{\( (\ali{in\_neigh}_{\ali w}, \; \ali{msgs}_{\ali w}) := \up \ell v(w)\).}
			\If{\(u \in \ali{in\_neigh}_{\ali w}\)}
				\State{\(\bcmessages v(\Id u) := \ali{msgs}_{\ali w}(u)\)}
			\Else
				\State{\(\bcmessages v(\Id u) := \bot\)}
			\EndIf
		\EndFor
	\EndProcedure
\end{algorithmic}
\end{algorithm}

For \(k=1\), each node
simply stores its own message in its local memory, and reads its neighbors'
messages. 

For \(k>1\), the algorithm follows the guidelines 
of \NesetrilPOM, but only the message coming from a specific witness of
the edge is considered, as previously done by the procedure \(\rroute k\).
Let us fix a sender \(u\), and a receiver~\(v\).
Once again, we
mimic the diagram of Eq.~\eqref{eq:diagram-u-w-v}.
First, \(u\)
broadcasts its message \(M_u\) to all its neighbors in \(G_{\ell}\). Then, for each of its in-neighbors $x$ in \(\Directed{G_k}\), 
\(w\)~broadcasts $x$'s
identifier as well as the message $M_x$ sent by~$x$ in \(G_{k-\ell}\). Formally, the messages received by
\(w\) are function from \(\Neigh{\ell}{w}\) to the set of possible messages. Node
\(w\) broadcasts the restriction of this function to its in-neighbors
\(\InNeigh{\ell}{w}\).
Finally, \(v\)~receives the message from~\(w\), and checks that \(w\) indeed
transmitted the message from~\(u\). If it is the case, then the received message is output,
otherwise, an error is detected.

\begin{lemma}
\label[lemma]{lem:lowtd:bc}
For every $k\geq 1$, Procedure \(\rbc{k}\) converges in \(k\) rounds, and has
space complexity \(\mathcal O(\log n + |M|)\) bits per node, where $|M|$ denotes the size of the broadcast message~$M$.
\end{lemma}

\begin{proof}
The proof is a mere induction on~$k$. By construction, \(\rbc{1}\) converges in one round, and has space complexity \(\mathcal O(|M|)\) bits. 
For \(k > 1\), \(\rbc{k}\)  simultaneously executes, for all \(\ell < k\), an instance of
\(\rbc{\ell}\) and an instance of \(\rbc{k-\ell}\). By induction the former converges in \(\ell\)
rounds, and the latter in \(k-\ell\) rounds. Therefore, their composition converge in \(K\) rounds.
Moreover, the broadcast messages contain the sets  of identifiers (\(\InNeigh{\ell}v\)), $\ell<k$, with bounded size, and the sets of messages (\(\down \ell v|_{\InNeigh{\ell}v}\)), $\ell<k$, with bounded size.
By induction, each of the broadcast procedure uses \(\mathcal O(\log n + |M|)\) bits per node, and \(\rbc{k}\) does not use any additional memory.
\end{proof}

\subsection{Self-Stabilizing Acyclic Orientation}
\label{sec:lowtd:orient}

For every $k\geq 1$, the role of Procedure \(\rorient k\) is to orient the edges of \(G_k\) in such a way that each \(v\in V\) has in-degree
at most \(4C_k\) in \(\vec{G}_k\), where \(C_k\) is an upper bound on the degeneracy of~\(G_k\).
The algorithm and its proof
are quite similar to what was exposed in \Cref{sec:orientation}.
Recall that we partitioned the set \(V\) of vertices in \(V_1, \dots, V_q\),
where \(q = \lfloor \log n\rfloor\), and that each node \(v\) maintained a variable
\(\Part v\), which is the index \(j\) of the set \(V_j\) to which \(v\) currently believes it belongs.
The main difference here is that, instead of considering the communication network~\(G\), we are now dealing with the virtual
graph~\(G_k\). For that reason, each node $v$ now perpetually broadcasts its current value
of \(\Part v\) using \(\rbc{k}\). Each node $v$ receives the value broadcast by its neighbors
in \(G_k\), and uses it to update \(\Part v\). This means that the message broadcast by \(v\), \(\Part v\), might change throughout the execution of the routine. The key is that, even under that constraint, nodes \(u \in N_k(v)\) receive \(v\)'s updated message after at most \(k\) rounds or delay.
The procedure is detailed in Algorithm~\ref{alg:orient-z}. As in \Cref{sec:orientation}, the value of \(\Part v\) is
upper-bounded by some \(m = \Theta(\log n)\).

\begin{algorithm}
\caption{Bounded In-Degree Acyclic Orientation of \(G_k\), for $k\geq 1$}
\label{alg:orient-z}
\begin{algorithmic}[1]
	\Procedure{\(\rorient k\)}{\(\Neigh{\ell}v, \Route{\ell}v\) for \(\ell \in [k]\), 
		\(\InNeigh{\ell}v\) for \(\ell \in [k-1]\)}
        \startalgo
		\State{\(\parts v := \rbc{k}(\Part v)\)}
		\State{\(\Part v \gets \min\big\{m,\; \min\{p \in \N : 
			|\{u \in \Neigh{k}v : \parts v(u) \geq p\}| \leq 4C_k\}\)\big\}}
        \startout
		\State{\(\InNeigh{k}v := \{u \in \Neigh{k}v \mid 
        (\Part v, \Id v) < (\parts v(u), \Id u) \}\)}
        %(\Part v < \parts v(u)) \vee \big((\Part v = \parts v(u) \wedge \Id v < \Id u)\big)\}\)}
	\EndProcedure
\end{algorithmic}
\end{algorithm}

\begin{lemma}
\label[lemma]{lem:lowtd:orient}
For every $k\geq 1$, the procedure \(\rorient k\) converges in \((k+1) \log n\) rounds, and has space complexity \(\mathcal O(\log n)\) bits at each node.
\end{lemma}

Because the input given to \(\rbc k\) in \(\rorient k\) depends on \(\rbc k\)'s own output, we cannot use \Cref{lem:model:composition} to prove its convergence. Instead, we provide an ad hoc proof. It uses all the ideas exposed in \Cref{sec:orientation}, and adds a subtle analysis of routines \(\rbc \ell\) and \(\rroute \ell\). The general structure of the proof is the following.
\begin{itemize}
    \item By contradiction, we assume the existence of an infinite execution of $\rorient k$, which allows us to define the set \(U\subseteq V\) of vertices that are
    activated infinitely often during that execution.
    \item If \(v\in U\) and \(u \in \Neigh{k}v\), then \(v\) receives a message
    \(\parts v(u)\) from \(u\). The message traversed a path of length \(p\) from
    \(u\) to \(v\), as determined by the routing procedure. If any vertex of this path
    is in \(V\smallsetminus U\) then, after some time, that vertex stops being activated, so the delivered
    message \(\parts v(u)\) become constant after some time. Otherwise, every node in the path
    is activated infinitely often, and so the message \(\parts v(u)\) will be regularly updated.
    \item We partition \(U\) into sets \(U_1, \dots, U_m\), and prove that the variable \(\Part v\)
     of nodes \(v\in U\) stabilizes progressively, starting with nodes in \(U_1\)
    and finishing with the nodes in \(U_m\). This implies that the execution is finite, which yields a 
    contradiction.
\end{itemize}

\begin{proof} Fix a graph \(G = (V,E) \in \mathcal G\).
Let $k\geq 1$, and let us assume for the purpose of contradiction that there exists an infinite \(x\)-execution \(\gamma=(\gamma_t)_{t\geq 0}\) of \(\rorient k\) for some input vector $x \in \Input^V$. Let \(U \subseteq V\) be the set of nodes of $G$ that are activated infinitely often in \(\gamma\). There exists a time
\(T_0 \in \N\) such that, after \(T_0\) steps, only processes in \(U\) are activated by the
daemon. The fact that the  nodes in \(V\smallsetminus U\) are never activated after $T_0$ may prevent the transmission of broadcast messages between vertices. In
order to account for that fact, we need to take a deeper look at how the broadcast
and routing procedure interact.

Let us now consider the broadcast procedure \(\rbc{k}\), and let \(v\in U\). For each of its neighbors \(u \in \Neigh{k}v\) in \(G_k\), \(v\)
receives a message from \(u\). This message transits through a witness
\(w = \Route{k}v(u)\) of the edge \(\{u,v\}\). Inductively,
\(w\) receives a message from~\(u\), and \(v\) receives a message from~\(w\). 
For each one these two messages, there is another witness, and so on until we are down to level
\(1\) broadcasts. These witnesses together form a path along which \(u\)'s message
transits to reach~\(v\). More formally, let us define the path \(\route{m}{u}{v}\)
by induction, as follows:
\begin{itemize}
    \item \(\route 1 u v = [u, v]\),
    \item \(\route k u v = \route \ell u w \circ \route {k-\ell} w v\), 
\end{itemize}
where
    \(w = \Route{k}v(u)\), \(\ell\) is such that \(w \in \OutNeigh{k-\ell}v\), and 
    \(\circ\) denotes the concatenation of paths.
For \(v \in U\), and \(u \in \Neigh{k}v\), if \(\route k u v \subseteq U\), then \(v\)
receives \(u\)'s message with at most \(k\) \(U\)-rounds of delay. Otherwise, at least one node
in \(\route \ell u v\) is frozen after \(T_0\), so the message received by \(v\) is constant.
This idea is formalized in the following claim.

\begin{claim}
    \label[claim]{claim:lowtd:delay}
    Let \(\ell\in[k]\) and let \(T_1\) be a time after the end of the \(\ell\) first \(U\)-rounds following \(T_0\).
    For all \(t \geq T_1, v \in U\), and \(u \in \Neigh{\ell}v\),
    the following is true:
    \begin{itemize}
        \item If \(\route \ell u v \subseteq U\), then there exists \(t' \geq T_0\) such that
        \begin{itemize}
            \item \(t\) occurs during the \(\ell\) first \(U\)-rounds following \(t'\),
            \item \(\parts v^t(u) = \Part u^{t'}\)
        \end{itemize}
        In other words, the message sent by \(u\) has at most \(\ell\) \(U\)-rounds of delay.
        \item Otherwise, \(\parts v^t(u) = \parts v^{T_1}(u)\).
    \end{itemize}
\end{claim}

\begin{proof}\triangleqed
    We prove the claim by induction on \(\ell \in[k]\). \(\rbc{\ell}\) is nothing but
    a composition of broadcasts of smaller levels. 
    
    First, let us assume that
    \(\route \ell u v \subseteq U\). 
    
    \begin{itemize}
        \item For \(\ell=1\), \(v\) obviously receives \(u\)'s message
    after a single \(U\)-round of delay. 
    
        \item For \(\ell>1\), let \(w = \Route{\ell}v(u)\) and \(j\) such that
    \(w \in \OutNeigh{\ell-j}v\). Node \(w\) receives \(u\)'s message after at most \(j\)
    \(U\)-rounds of delay, and \(v\) receives \(w\)'s message after at most \(\ell-j\)
    \(U\)-rounds of delay, for a total \(\ell\) \(U\)-rounds of delay.
 \end{itemize}
 
    Let us now assume that \(\route \ell u v \not\subseteq U\). 
    
   \begin{itemize}
        \item     For \(\ell=1\), since \(v \in U\), we have 
    \(u \not \in U\). Thus, the message sent by \(u\) cannot change after \(T_0\). So, at most
    one \(U\)-round after \(T_0\), \(v\) receives \(u\)'s message. 
    
    \item For \(\ell>1\),
    we keep the same notations as previously for \(w,j\), and we consider two cases:
    \begin{itemize}
        \item If \(\route {\ell-j} w v \not\subseteq U\), then, by induction, the message received
        by \(v\) is constant \(\ell-j\) \(U\)-rounds after \(T_0\).
        \item If \(\route {\ell-j} w v \subseteq U\), then \(\route j u w \not \subseteq U\). By
        induction the message received by \(w\) is constant \(j\) \(U\)-rounds after
        \(T_0\). Then, again by induction the broadcast from \(w\) to \(v\) adds at most \(\ell-j\) \(U\)-rounds
        of delay to the message.
    \end{itemize}
     \end{itemize}
     This completes the proof of the claim.
\end{proof}

Let us now define a partition \(U_1, \dots, U_m\) of \(U\), where \(m\) is the maximum value that \(\Part v\)
can take.
The main difference with \Cref{sec:orientation} is that a node \(v \in U\) might receive an
erroneous message from some \(u \in V\) whenever \(\route k u v \not \subseteq U\). However, in
that case, the received message is constant after \(T_1\). For \(\ell<m\), let us define:
\begin{align*}
U_\ell = \Big\{ v \in U \smallsetminus \bigcup_{j=1}^{\ell-1} U_j \;:\; &
\Big|\Big\{u \in \Neigh{k}v : 
\big(\route k u v \subseteq U \wedge u \not\in \bigcup_{j=1}^{\ell-1} U_j \big)\\
& \vee  \big(\route k u v \not\subseteq U \wedge \parts v^{T_1}(u) \geq \ell\big)
\Big\}\Big| \leq C \Big\}.
\end{align*}
For \(\ell=m\), we take the remainder of the nodes in \(U\), i.e., 
$
U_m = U \smallsetminus \bigcup_{j=1}^{m-1} U_j.
$

\begin{claim}
    \label[claim]{claim:lowtd:partition}
    Let \(\ell < m\), and let \(t \geq T_1\) be a time at least \(1+(\ell-1)(k+1)\) \(U\)-rounds after
    \(T_1\). For every  \(j \in [\ell]\), we have
    $
    \{v \in U \mid \Part v = j\} = U_j.
    $
\end{claim}

\begin{proof}\triangleqed
    By induction on \(\ell\). For convenience, denote \(\Fpart v t\) the transition
    function that updates \(\Part v\), that is:
    \[
    \Fpart v t = \min\Bigl(m, \min\bigl\{p \in \N,
    |\{u \in \Neigh{k}v, \parts v^t(u) \geq p\}| \leq C\bigr\}\Bigr)
    \]

    For \(\ell=1\), since for all \(u,v\), \(\parts v(u) \geq 1\), we have that
    \[v \in U_1 \iff |\Neigh{z}v| \leq C \iff \Fpart v t = 1.\] After one \(U\)-round,
    each node \(v \in U\) has updated \(\Part v\) according to \(\Fpart v t\), thus we do have 
    \(\{v \in U \mid \Part v = 1 \} = U_1\).

    Now, let us assume that the claim holds for \(\ell \geq 1\), and let us prove it for \(\ell+1\). By induction, for
    any time \(t\) at least \(1 + (\ell-1)(k+1)\) \(U\)-rounds after \(T_1\), we have that
    \(\{v \in U, \Part v^t = j\} = U_j\) for all \(j\in [\ell]\). By
    \Cref{claim:lowtd:delay}, for any time \(t'\) at least \(k\) \(U\)-rounds after \(t\), we
    have:
    \begin{align*}
    & \{u \in \Neigh{k}v \mid \route k u v \subseteq U \wedge u \in U_j \}\\
    = & \{u \in \Neigh{k}v \mid \route k u v \subseteq U \wedge \parts v^{t'}(u) = j\}.
    \end{align*}
    It follows that 
    \begin{align*}
    &\big\{u \in \Neigh{k}v, \route k u v \subseteq U \wedge u \not\in \cup_{j=1}^\ell U_j \big\}\\
    = & \big\{u \in \Neigh{k}v, \route k u v \subseteq U \wedge \parts v^{t'}(u) \geq \ell+1\big\}.
    \end{align*}
    Moreover, since \(t' \geq T_1\), we get
    \begin{align*}
    &\big\{u \in \Neigh{k}v, \route k u v \not \subseteq U \wedge \parts v^{T_1}(u) \geq \ell+1\big\}\\
    =& \big\{u \in \Neigh{k}v, \route k u v \not \subseteq U \wedge \parts v^{t'}(u) \geq \ell+1\big\}.
    \end{align*}
    The two previous equations imply that, at time \(t'\), for all \(v \in U\),
    \[\Fpart v {t'} = \ell+1 \iff v \in U_{\ell+1}.\] For all \(t''\) at least one
    \(U\)-round after \(t'\), each node \(v\in U\) has updated \(\Part v\), thus
    \[\Part v = \ell+1 \iff v \in U_{\ell+1}.\] Since \(t\) is \(1 + (\ell-1)(k+1)\) rounds after \(T_1\),  
    \(t'\) is \(k\) \(U\)-rounds after \(t\), and \(t''\) is \(1\) \(U\)-round after \(t'\),
    we get that, in total, \(t''\) is \(1 + \ell(k+1)\) \(U\)-rounds after \(T_1\), as claimed.
\end{proof}

\Cref{claim:lowtd:partition} with \(\ell=m-1\) implies that, \(1+(m-2)(k+1)\) \(U\)-rounds
after \(T_1\), the value of each \(\Part v, v \in U\) has stabilized, and will not be updated
anymore. Then, by convergence of the \(\rbc k\) procedure (Lemma \ref{lem:lowtd:bc}), the
execution is finite. This gives us the expected contradiction, and thus the
algorithm converges.

It only remains to prove that the convergence happens in \((k+1)\log n\) rounds. Since we now know that the execution is finite,
each round is finite. Let \(U=V\), in particular \(U\)-rounds are classical rounds, and they are finite. Let \(q=\lfloor\log n\rfloor\), and note that \(U_1, \dots, U_{q}\) form a partition of \(V\) by the same argument used for the partition \(V_1, \dots, V_q\) in \Cref{sec:orientation}. By \Cref{claim:lowtd:partition} with \(\ell=q\),
this implies that the value of each \(\Part v, v\in V\) stabilizes after \(1 + (q-1)(k+1)\) rounds.
Then, by \Cref{lem:lowtd:bc}, the \(\rbc k\) procedure converges in at most \(k\) additional
rounds, for a total of \(1 + (q-1)(k+1) + k = q(k+1) = (k+1)\lfloor \log n\rfloor\) rounds.
\end{proof}

\subsection{Self-Stabilizing Transitive Broadcast}
\label{sec:lowtd:tbc}

The procedure \(\rtbc\) from \NesetrilPOM allows each node \(u\) to send a message
\(\mu_v\) to all nodes \(v\) such that there is
a directed path of length at most \(p\) between \(u\) and \(v\) in \(\Gplus\), which can be either \emph{forward} \(u
\rightarrow v\) or \emph{backward} \(u \leftarrow v\). In \(\Gplus\), the
in-degree of each node is bounded by a constant \(C\). Therefore, a node can only
receive a bounded number of messages along forward paths of length at most
\(p\) since there can be at most \(C^k\) messages for paths of length exactly
\(k\).
However, this argument does not hold for backward paths as the out-degrees
might be unbounded, up to \(\mathcal O(n)\). As a result, it is possible to find
counter-examples for which the algorithm \(\rtbc\) from \NesetrilPOM  results in a high congestion on some edge. This bug can however be fixed. 
Our procedure \(\rdtbc\) sends messages along forward paths only,
avoiding backward paths altogether. It is detailed in Algorithm \ref{alg:tbc}.

\subparagraph{Remark.} 

When considering algorithms with \(\cO(\log n)\) space complexity,
the state model is weaker than the \CONGEST model. For that reason, \Cref{alg:tbc}
can also be used to patch the algorithm of \NesetrilPOM in the \CONGEST model (in conjunction with the coloring algorithm described in the next section).

\medskip

In \(\rdtbc\), each node 
maintains the list \(L_k\) of all messages received \emph{from distance \(k\)}, and sends it using the procedure \(\rbcplus\), which transmits messages
along (forward) edges in \(\Gplus\). Formally, \(\rdtbc\) is a composition of
\(p\) different instances of \(\rbcplus\). Because their might be erroneous states, a node \(v\) might receive different messages from the same node \(u \in N_0^-(v)\) but through different paths. To make sure that each \(v\) receives only one message from \(u\), we do the following: Instruction~\ref{ins:tbc:candidates} ensures that we choose the shortest path, and for two paths of the same length Instruction~\ref{ins:tbc:messages} chooses the smallest identifier of the last node of the path.

\begin{algorithm}
\caption{Simulation of \(\Gplus\) and \(\Directed{G_0}\)}
\label{alg:tbc}
\begin{algorithmic}[1]
	\Procedure{\(\rbcplus\)}{\(\mu_v, \forall k \in [q], \Neigh{k}v, \InNeigh{k}v, \Route{k}v\)}
        \startalgo
		\ForAll{\(k=1, \dots, q\)}
			\State{\(\ali B_k := \rbc{k}(\mu_v)\)}
		\EndFor
        \startout
		\ForAll{\(u \in \bigcup_{k=1}^q \InNeigh{k}v\)}
			\State{\(\ali k := \min \{\ell \in [q] \mid u \in
				\InNeigh{\ell}v\}\)}
			\State{\(\bcmessages v(u) := \ali B_{\ali k}(u)\)}
		\EndFor
	\EndProcedure
    \\
	\Procedure{\(\rdtbc\)}{\(\mu_v, \forall k \in [q], \Neigh{k}v, \InNeigh{k} v,
		\Route{k}v\)}
        \startalgo
		\State{\(\ali L_0 := \{(\Id v, \mu_v)\}\)}
		\ForAll{\(k=1, \dots, p\)}
			\State{\(\ali B_k := \rbcplus(\ali L_{k-1})\)}
            \State{\(\ali{C}_k := \{(sender, id, m) \mid (id,m) \in \ali B_k(sender) \wedge \forall m'\; (id, m') \not\in \bigsqcup_{j=0}^{k-1} L_j\}\)} \label{ins:tbc:candidates}
			\State{\(\ali L_k := \{(id,m) \mid \exists s\; (s,id,m)\in \ali{C}_k \wedge s = \min \{s' \mid \exists m'\; (s',id,m') \in \ali{C}_k\}\)} \label{ins:tbc:messages}
		\EndFor
        \startout
		\State{\(\bcmessages v := \bigsqcup_{k=1}^p \ali L_k\)}
	\EndProcedure
\end{algorithmic}
\end{algorithm}

\begin{lemma}
\label[lemma]{lem:lowtd:tbc}
Procedure \(\rdtbc\) converges in \(pq\) rounds and has space complexity \(\mathcal
O(\log n + |\mu|)\) bits, where \(|\mu|\) is the size of the message broadcast by \(\rdtbc\).
\end{lemma}

\begin{proof}
    Procedure \(\rbcplus\) runs simultaneously \(q\) instances of the broadcast procedure.
    By Lemma~\ref{lem:lowtd:bc}, each of them converges in at most \(q\) rounds,
    thus so does \(\rbcplus\). Moreover, since each instance of the broadcast procedure
    uses \(\mathcal O(\log n + |\mu|)\) space, so does \(\rbcplus\).

    Procedure \(\rdtbc\) is the composition of \(p\) instances of \(\rbcplus\). Thus, it
    converges in \(pq\) rounds. It only remains to show that the messages that are broadcast, that is, the lists \(L_k\) for each \(k < p\), consume at most \(\mathcal O(\log n + |\mu|)\) bits. The list 
    \(L_k\) contains the messages (and identifiers) of the distance \(k\) in-neighborhood
    in \(\Gplus\). Since \(\Gplus\) is the union of all \(\Directed{G^k}\),
    and since each of them has bounded in-degree, so does \(\Gplus\)). Thus each \(L_k\) has bounded
    size, and each element of \(L_k\) use \(\mathcal O(\log n+ |\mu|)\) bits.
\end{proof}

\subsection{Self-Stabilizing Final Coloring}
\label{sec:lowtd:color}

Finally, the coloring procedure from \NesetrilPOM must be modified to account for the fact
that \(\rdtbc\) 
 transmits messages along forward edges only. Our solution is a variant of the
Cole-Vishkin algorithm~\cite{COLE198632}, which is a standard technique for coloring (non-directed) graphs with bounded degree. We merely replace the bounded degree condition by
 bounded in-degree.
We describe the algorithm in the \CONGEST model, and then show how to make it self-stabilizing.

\subsubsection{Congest algorithm}

We will actually just sketch the \CONGEST algorithm. For more details on this type of algorithms (and a proof of correctness), we refer  to \BarenboimElkin{}  or \Peleg{}.

Let us briefly recall the application of the Cole-Vishkin algorithm for coloring rooted trees. An iteration of the
algorithm takes a coloring \(c^1_v, \dots, c^k_v\) of each node $v$, on \(k\) bits, and generates a new
coloring on \(\lceil\log k\rceil +1\) bits. Every node \(v\) broadcasts its current
color to all its children, compares its color with
that of its parent~\(u\), and identifies  the smallest index \(j\) such that
\(c^j_v \neq c^j_u\). Then, \(v\) updates its  color as the pair \( (j, c^j_v)\).
In our setting, \(v\) does not have a single parent, but has a number of
in-neighbors bounded by some constant~\(C\). For each in-neighbor~\(u\), node \(v\)
determines the corresponding pair \( (j_u, c^{j_u}_v)\). The new color of \(v\) is
then the set of all these pairs. The resulting color is on \(C(\lceil \log
k\rceil+1)\) bits. Since the identifiers form an initial coloring with colors on \(\log n\) bits, we
can iterate this process, and obtain a \(\mathcal O(1)\)-coloring in
\(\cO(\log^*n)\) rounds.

\subparagraph{Remark.} The above description assumes that each node receives a message from each of its in-neighbors at each round. As we apply this algorithm on the simulated graph \(\Directed{G_0}\), each of these rounds actually requires an execution of \(\rdtbc\). This is nevertheless fine since each execution of \(\rdtbc\) lasts for \(pq=\cO(1)\) rounds.

\subsubsection{Self-stabilizing version}

The powerful transformer from \Transformer produces a silent, self-stabilizing algorithm \(\Trans(\Alg)\) given as input any algorithm \(\Alg\) in the state model, and a known bound \(B\) on the execution time of \(\Alg\). \(\Trans(\Alg)\), converges in \(B\) rounds, and uses \(\cO(B\cdot S)\) memory, where \(S\) is the space complexity of \(\Alg\). One could be tempted to apply this result to the \CONGEST version of Procedure \(\rdcolor\). Indeed, \(B=\log^*n\), and each color (except the first one) use \(S = \cO(\log\log n)\) bits, and so the resulting algorithm would use \(\cO(B\cdot S) = \cO(\log^* n \log \log n) = o(\log n)\) bits. However, since we execute the algorithm on the virtual graph \(\Directed{G_0}\), we must also take into account the costs of the procedure \(\rdtbc\), which requires \(\Theta(\log n)\) bits of memory. Thus, applying the transformer directly would yield a space complexity of \(\cO(\log^* n \log n)\), which is larger than the expected \(\cO(\log n)\). 

So, instead of applying blindly the transformer from \Transformer, we design an algorithm inspired from that transformer, but adapted to our setting. The main idea of \Transformer is that each node \(v\in V\) constructs a transcript of the execution of the original algorithm \(\Alg\). The transcript contains the list of all the states of \(v\) during all the rounds of its execution of \(\Alg\) (hence the bound \(\cO(B\cdot S)\) on the space complexity). The transcript is used by \(\Trans(\Alg)\) to check that the current execution does correspond to a correct execution of \(\Alg\). It is  also used do design \(\Trans(\Alg)\) by having each node $v$ computing its \(k\)-th step based on the \((k-1)\)-th step of its neighbors' transcripts. Our algorithm uses the same idea, the main difference being that each node \(v \in V\) needs to broadcast its transcript to its out-neighbors \(u \in N_0^+(v)\) using procedure \(\rdtbc\).

Our self-stabilizing algorithm is formally described in \Cref{alg:color}. Let \(s=\cO(\log^* n)\) be the number of rounds necessary for the execution of the \CONGEST version of the algorithm on a ``read'' (i.e., non virtual) graph, that is, after excluding the rounds necessary for the execution of \(\rdtbc\). Let \(k\in [s]\). During the \(k\)-th round, the \CONGEST algorithm constructs a coloring \((\varC k v)_{v\in V}\). For \(k=1\), \(\varC 1 v\) is defined by \(\varC 1 v = \Id v\). For \(k > 1\), \(\varC k v\) is defined inductively as a function \(\Delta_k\) of \(\varC {k-1} v\) and \(\{\varC {k-1} u \mid u \in N_0^-(v)\}\), where we recall that \(N_0^-\) denotes the in-neighborhood in \(\Directed{G_0}\). Our algorithm maintains variables \(\varC k v\), and updates them using~\(\Delta_k\). However, a node $v$ does not have direct access to the variables \(\varC {k-1} u\) of its neighbors \(u \in N_0^-(v)\). So $v$ actually considers the messages \((id, m)\) output by procedure \(\rdtbc\), where the message \(m\) is the transcript of node \(id\). Thus, \(m_{k-1}\) eventually contains \(\varC {k-1} u\), where \(u \in N_0^-(v)\) is the node such that \(\Id u = id\).

\begin{algorithm}
\caption{Coloring of \(\Directed{G_0}\)}
\label{alg:color}
\begin{algorithmic}[1]
	\Procedure{\(\rdcolor\)}{\(\forall k \in [q], \Neigh{k}v, \InNeigh{k} v,
		\Route{k}v\)}
        \startalgo
        \State{\(\bcmessages v := \rdtbc([\varC 1 v, \dots, \varC s v])\)}
        \State{\(\varC 1 v \gets \Id v\)}
		\ForAll{\(k=2, \dots, s-1\)}
			\State{\(\varC k v \gets \Delta_k(\varC {k-1} v, \{m_{k-1} \mid (id, m) \in \bcmessages v\})\)} \label{ins:color:varc}
		\EndFor
        \startout
		\State{\(\alias{color}v := \varC s v\)}
	\EndProcedure
\end{algorithmic}
\end{algorithm}

We now prove the correctness of routine \(\rdcolor\).

\begin{lemma}
    Procedure \(\rdcolor\) is correct, and converges in \(\cO(\log^* n)\) rounds.
\end{lemma}

\begin{proof}
    Assuming that the algorithm converges, its correctness is a direct consequence of the fact that both \(\rdtbc\) and the \CONGEST version of \(\rdcolor\) are correct. It thus suffices now to prove the convergence of \(\rdcolor\). As this proof of convergence is very similar to the one establishing the convergence of the procedures \(\rorient k\) (see \Cref{lem:lowtd:orient}), we will not provide all the details.

    Let us assume, for the purpose of contradiction, that there is an infinite execution \(\execution\) of \(\rdcolor\). Let \(U\subseteq V\) be the set of nodes that are activated infinitely often. Let \(T_0\) be a time such that no node \(v \in V\setminus U\) is activated after \(T_0\).
    The following claim is an analog of \Cref{claim:lowtd:delay}, its proof is similar and we do not detail it here.

    \begin{claim}
        \label[claim]{claim:lowtd:tbc-delay}
        Let \(T_1 \in \N\) be the time after the end of the first \(pq\) rounds following \(T_0\). Let us consider a node \(v \in U\), and let \(I = \{id \mid \exists m\;\text{s.t.}\; (id,m)\in \bcmessages v^{T_1}\}\). The following holds: 
        \begin{itemize}
            \item For every \(t \geq T_1\), node \(v\) receives messages from the same set of identifiers at time \(t\) as at time \(T_1\), i.e.
            \[
                I = \{id \mid \exists m\;\text{s.t.}\; (id,m)\in \bcmessages v^{t}\}.
            \]
            \item \(I\) can be partitioned in \(I^c \sqcup I^d\) such that
            \begin{itemize}
                \item for every \(id \in I^c\), the message \(m\) received from \(id\) is constant after \(T_1\);
                \item for every \(id \in I^d\), the identifier \(id\) is the identifier \(\Id u\) of a node \(u \in U\), and the message \(m\) received from \(id\) at a time \(t \geq T_1\) has at most \(pq\) \(U\)-rounds of delay.
            \end{itemize}
        \end{itemize}
    \end{claim}

    We now use \Cref{claim:lowtd:tbc-delay} to prove the following claim, which plays the  same role as \Cref{claim:lowtd:partition} in the proof of \Cref{lem:lowtd:orient}.

    \begin{claim}
        \label[claim]{claim:lowtd:color-partition}
        For every \(v\in U\), and every \(k \in [s]\), the value of \(\varC k v\) is constant after the first \(1 + (pq+1)(k-1)\) \(U\)-rounds following \(T_0\).
    \end{claim}

    \begin{proof}\triangleqed
        By induction on \(k\). For \(k=1\), the result is immediate. Assume \(k>1\). Let 
        \begin{itemize}
            \item \(t_0\) be the time after the end of the first \(1+(pq+1)(k-2)\) \(U\)-rounds following \(T_0\), 
            \item \(t_1\) be the time \(pq\) \(U\)-rounds after \(t_0\), and 
            \item \(t_2\) be the time \(1\) \(U\)-round after \(t_1\). 
        \end{itemize}
        Consider a node \(v\in U\), a time \(t \geq t_0\), and a message \((id,m)\in \bcmessages v^t\). We have that \(t \geq t_1 \geq T_1\), and so we can apply \Cref{claim:lowtd:tbc-delay}. In particular, at time \(t_1\), node \(v\) receives a message \(m'\) from \(id\). If \(id \in I^c\), then \(m = m'\). Otherwise, \(m\) has at most \(pq\) \(U\)-rounds of delay. Now, by induction, for every \(u \in U\), \(\varC {k-1} u\) is constant after \(t_0\), and both \(t,t_1\) occur at least \(pq\) \(U\)-rounds after \(t_{k-1}\). It follows that  \(m_{k-1} = m'_{k-1}\).
        This proves that the set \(\{m_{k-1} \mid (id, m) \in \bcmessages v\}\) is constant after \(t_1\). Observe now that, in Instruction~\ref{ins:color:varc}, the transition function for \(\varC k v\)  depends only on this set, and on \(\varC {k-1}v\), which are both constant after \(t_1\). By \Cref{lem:u-round}, \(\varC k v\) is thus constant after~\(t_2\).
    \end{proof}

    Let \(T_2\) be the time \(1+(pq+1)(s-1)\) \(U\)-rounds after \(T_0\), and let \(T_3\) the time \(pq\) \(U\)-rounds after \(T_2\). By \Cref{claim:lowtd:color-partition}, for all \(v \in U\), the value of \(\varC\dots v\) is constant after \(T_2\). Then, procedure \(\rdtbc\) converges in \(pq\) rounds, which means that the algorithm has converged by~\(T_3\).

    Finally, we can use \Cref{claim:lowtd:color-partition} with \(U=V\) to prove that the algorithm converges in \(1+(pq+1)(s-1) = \cO(\log^* n)\) rounds.
\end{proof}

\subparagraph{Remark.} The above proof does not use any specificity of procedure \(\rdcolor\). It could be generalized to prove that the transformer in \Transformer works even on a virtual graph simulated thanks to a procedure as \(\rdtbc\).

\begin{acks}
L.~Blin was partially supported by the Emergence project METALG of Université Paris Cité. 
P.~Fraigniaud was partially supported by the ANR projects DUCAT (ANR-20-CE48-0006), PREDICTIONS (ANR-23-CE48-0010), ENEDISC (ANR-24-CE48-7768-01), and the French PEPR integrated project EPiQ (ANR-22-PETQ-0007).
\end{acks}

%%%%%%%%%%%%%%%%%%%%%%%%%%%%%%%%%%
\end{document}